\documentclass[final,3p,times, 11pt]{elsarticle}
\makeatletter
\def\ps@pprintTitle{%
 \let\@oddhead\@empty
 \let\@evenhead\@empty
 \def\@oddfoot{}%
 \let\@evenfoot\@oddfoot}
\makeatother

\usepackage[titletoc,title]{appendix}

\makeatletter
  \@addtoreset{chapter}{part}
  \@addtoreset{@ppsaveapp}{part}
\makeatother

\usepackage{booktabs}
\usepackage[latin1]{inputenc}
\usepackage[english]{babel}
\usepackage{caption}
\usepackage{xcolor}
\usepackage{amsmath}
\usepackage{amsthm}
\usepackage{amsfonts}
\usepackage{relsize}
\usepackage{algorithm}
\usepackage{algcompatible}
\usepackage{setspace}
\let\Algorithm\algorithm
\renewcommand\algorithm[1][]{\Algorithm[#1]\setstretch{1.2}}
\usepackage{enumerate}
\usepackage{enumitem}
\usepackage{comment}
\usepackage{hyperref}
\usepackage[nameinlink]{cleveref}

\newtheorem{theo}{Theorem}
\newtheorem{prop}[theo]{Proposition}

\newtheorem{coro}[theo]{Corollary}
\newtheorem{examp}{Example}
\crefname{theo}{Theorem}{Theorems}
\crefname{prop}{Proposition}{Propositions}
\crefname{examp}{Example}{Examples}

\usepackage{eucal}

\newcommand{\A} {\mathcal{A}} 
\newcommand{\B} {\mathcal{B}}

\def\eps{\varepsilon}
\def\ckg{CKG}

\begin{document}
\pagestyle{plain}

\begin{frontmatter}

\title{The Competitive Knapsack Game}
\date{}

 \author[1]{Ulrich Pferschy}
 \author[2]{Rosario Scatamacchia}
 
  \address[1]{\small Department of Operations and Information Systems, University of Graz,\\ Universitaetsstrasse 15, 8010 Graz, Austria,\\
  {\tt ulrich.pferschy@uni-graz.at}}
  \address[2]{\small Dipartimento di Ingegneria Gestionale e della Produzione, Politecnico di Torino,\\ Corso Duca degli Abruzzi 24, 10129 Torino, Italy, \\ {\tt rosario.scatamacchia@polito.it}}
  
\begin{abstract}
Competition for a shared resource of limited capacity arises in many allocation problems, where a central mechanism decides which requests are satisfied.
We study the Competitive Knapsack Game, a two-player game in which, in every round, each player submits one of its items and a neutral mechanism packs the more efficient one into a common knapsack, while the losing item can be submitted again.
We analyze the game from the perspective of one player.
If the strategy of the opponent is unknown, no strategy can avoid an arbitrarily bad payoff, whereas against a submission list of the opponent there is a best response in which all submitted items are packed.
The bilevel problem in which the opponent chooses its list anticipating this best response is $\Sigma_2^p$-complete; moreover, pure Nash equilibria in list strategies may not exist, and both the price of anarchy and the price of stability are unbounded.
Against an arbitrary but fixed list, computing a best response is strongly NP-hard and inapproximable, and we propose an integer programming formulation for it.
Against selective greedy lists, in which a subset of the items is submitted by non-increasing efficiency, a best response is again a selective greedy list and can be computed by a pseudopolynomial dynamic program or by a more concise integer programming model.
Computational experiments show that best responses against selective greedy lists are computed within seconds for instances with up to 10000 items, whereas against arbitrary lists the integer programming formulation solves most instances with 1000 items.
\end{abstract}


\end{frontmatter}

\section{Introduction}\label{sec:intro}
Game-theoretic models have been studied in the context of combinatorial
optimization problems for many years~\cite{nisan2007}.
In many settings, several agents or players compete for the usage of a shared
resource, such as raw material, machine time, or financial assets
(see, e.g., \cite{Agnetis2014, bib:ampp2004}).
Access to the resource may be granted by a central decision mechanism that
aims at an effective usage of the resource.
This can be achieved, e.g., by an auction-type procedure evaluating offers
submitted by the players~\cite{krishna2010}, or by other decision
rules~\cite{Agnetis2015}.
Resources may be allocated either once and for all or over several rounds.

In this paper we consider a competitive allocation problem based on the
classical 0--1 knapsack problem (KP)~\cite{ Cacchiani2022,KePfPi04}, which we call
the \emph{Competitive Knapsack Game} (\ckg{}).
There are two players, denoted as $\A$ and $\B$, each owning a set of knapsack items with profits and
weights, who compete for the usage of a joint resource of limited capacity.
The central decision mechanism allocates the resource in rounds.
In every round, each player submits one item, and the decision mechanism selects the one with higher efficiency, i.e., with the larger profit-to-weight ratio, since it promises a better utilization of the resource.
The selected item is permanently added to the solution set (i.e., it is packed into the knapsack), and the residual capacity is reduced by its weight.
The losing item is handed back to its owner and may be submitted again in later rounds.
Each player aims to maximize the total profit of its own items included in the solution set.
From the perspective of the decision mechanism, this selection rule resembles the criterion of the classical greedy heuristic for KP, which considers items in non-increasing order of efficiency.

It seems natural for a player to submit in each round its most efficient remaining item.
However, each player faces a trade-off.
An item with high efficiency but small profit (and hence very small weight)
has a good chance of being selected, but contributes little profit.
On the other hand, an item with large profit but also large weight, i.e.,
moderate efficiency, would contribute a lot, but is less likely to be
selected.
Moreover, since all information is public, a player's submissions should also
take the opponent's items into account.
For instance, a player may submit an item strategically just to reduce the
residual capacity such that the opponent's large items no longer fit.
This strategic interaction between the players is the focus of this paper.

Through the study of \ckg{} we continue a line of research developed
in~\cite{NiPa11} and~\cite{MaNi13}.
In these works, the items of the two players have only weights, the decision
mechanism selects either the larger or the smaller of the two submitted items,
and each player wants to maximize~\cite{NiPa11} or minimize~\cite{MaNi13} the
total weight of its own selected items.
Thus, these settings can be seen as subset sum counterparts of \ckg{}.
Adding profits to the items gives a more accurate representation of the value
of resource utilization.
Moreover, selecting the more efficient item is a more natural and meaningful
rule for the decision mechanism than a comparison of weights alone.

As a practical illustration of \ckg{}, consider the allocation of a research
budget.
Two research groups, say a computer science group (player $\A$) and a mathematics
group (player $\B$), compete for funding in a shared grant program with a fixed
budget.
Each group has a portfolio of research projects.
Every project has an estimated cost (weight) and an expected scientific output
(profit), measured, e.g., by anticipated publications, citations, or societal
impact.
The efficiency of a project is then its expected output per euro of requested
funding.
In each round, both groups submit one project proposal.
An independent scientific committee, acting as the neutral decision mechanism,
funds the proposal with the higher efficiency, i.e., the best value for money.
The losing proposal is returned and can be resubmitted later, as long as the
residual budget still covers its cost.
Each group aims to maximize the total output of its own funded projects, not
the total scientific output of the program.
Hence, a group might deliberately submit a cheap, highly efficient ``decoy''
project, even though it is not among its most valuable ones.
The purpose is to consume just enough budget so that the opponent's most
profitable but costly projects can no longer be funded.

\subsection{Related literature}\label{sec:lit}

Even for relatively simple problems, such as the Subset Sum Problem, a game perspective opens up a variety of interesting research questions.
A first line of research considers two players who submit their items to a
central decision maker in a fixed number of rounds. 
In \cite{NiPa11}, each of two agents owns a set of weighted items, and in every round both agents simultaneously submit one item. The
decision mechanism selects either the larger item (Rule~1) or the smaller item
(Rule~2) for inclusion in the solution set. The losing item is either discarded
or can be reused in later rounds. Each agent wants to maximize the total weight
of its own selected items. From a centralized perspective, the authors analyze
the number and computational complexity of Pareto efficient solutions, the
ratio between the best and the worst efficient solution, and the existence of
Nash equilibria. From the perspective of a single agent, they derive maximin
strategies, which optimize the agent's payoff in the worst case. They also
derive best response strategies for the case where the opponent's submission
in the current round is known. Depending on the rule, such a best response can
be optimal, can reach a constant competitive ratio, or can perform arbitrarily
badly. The minimization counterpart, in which each agent wants to keep the
total weight of its selected items as small as possible, is studied in
\cite{MaNi13}. 
For this setting, the authors give
minimax strategies, which are easy to compute except for one case that
requires a dynamic program. 
They also give best response strategies, which are
optimal under Rule~2, while under Rule~1 only bounded or no constant
competitive ratios can be reached. Our setting extends these subset sum games: items have both profits and weights, the
decision mechanism selects the more efficient item, and losing items are handed back to their owners. 
In contrast to \cite{NiPa11,MaNi13}, in \ckg{} a strategy of $\B$ that does not know the strategy of $\A$ may obtain a payoff arbitrarily smaller than the best obtainable one (see Proposition~\ref{pr:1}), so we focus on best responses against known strategies.

A different type of subset sum game was introduced in
\cite{DaNi14}. As in our setting, two players
submit items to a knapsack of limited capacity. However, the players act
alternately and there is no central decision maker: every item that fits is
packed, and each player wants to maximize the total weight of its own packed
items. The authors show that computing an optimal strategy for a player is
NP-hard. 
They analyze natural greedy-based heuristics and also show that the price of anarchy is unbounded and that greedy-type strategies have no bounded performance ratio when the game is extended to
items with profits.
Continuing this research, the work \cite{PiWo21} characterizes the
complexity and approximability of this game for three types of adversaries:
hostile, selfish, and greedy. Against a hostile or a selfish adversary,
finding an optimal strategy is PSPACE-complete and cannot be
approximated within any constant factor unless P $=$ NP.
Against a greedy adversary, the problem is weakly NP-complete and
solvable in pseudopolynomial time. It admits a PTAS but no FPTAS.
Recently, \cite{Garvardt2025} extended this work and gave parameterized complexity results. 
They also introduced a so-called \emph{protective} variant of the game, where one player wants to guarantee a certain minimum payoff for the other player.

Another game theoretic framework based on the knapsack problem is the Stackelberg knapsack game, studied in~\cite{PfeStackel19,Lee2025,PfeStackel21} (see also~\cite{Boehnlein2023}).
In this bilevel setting, the items are partitioned into the items of the leader and the items of the follower.
The follower solves a knapsack problem over all items, while the leader wants to maximize the payoff it obtains from its own items included in the follower's solution.
To have its items selected, the leader can make them more attractive to the follower by setting their weights~\cite{PfeStackel19,Lee2025} or offering
profits as incentives~\cite{PfeStackel21}, which in turn reduces its own payoff.
Hardness results and algorithms are derived both for a follower who solves the knapsack problem to optimality and for a follower with bounded computational power who applies a suboptimal greedy-type algorithm known to the leader.

Previously, Stackelberg knapsack games were considered in~\cite{Qiu2015, Chen2013}.
There, a common set of items is considered, but each of the two agents has its own knapsack.
An item could be packed in both knapsacks, which changes its value.
The leader wants to maximize the total value of packed items assuming a selfish behavior of the follower.

Since we will also consider \ckg{} in a bilevel setting, it should be pointed out that various bilevel knapsack problems have been treated extensively in the literature following up on the seminal paper~\cite{CaCaLoWo14}, where three standard bilevel knapsack problems are reviewed and shown to be $\Sigma_2^p$-complete.

Instead of two players, \cite{Wang2010} considers a number of actors (each of them with its own budget) organized in two groups. 
These compete for a given set of projects in a bidding process.
The paper considers Nash equilibria, the price of anarchy and profit sharing in each group.

In a social choice setting, a multiagent knapsack problem was considered in~\cite{Flusch2019}.
It deals with items having costs (i.e., weights) and a global budget. 
Voters assign utilities to every item expressing their preferences.
Under various rules these individual preferences are extended to aggregated preferences over knapsack solutions.
Besides individual efficiency, solutions respecting fairness and diversity are sought.

\subsection{Our contribution}\label{sec:contr}

Throughout the paper, we analyze \ckg{} through the eyes of player $\B$.
Our goal is to establish best response strategies, or a lack thereof, for $\B$ under various assumptions on the behavior of player $\A$. 
It turns out that $\B$ cannot avoid a payoff that is arbitrarily worse than the best achievable one if the strategy of $\A$ is totally unknown and arbitrary (Proposition~\ref{pr:1}).

However, a more promising setting arises if $\A$ sticks to a so-called \emph{list strategy}.
This is a very natural approach where $\A$ arranges its items in a fixed order, i.e., in a list, and submits items according to this list (each item is submitted until it is either selected or the remaining capacity gets smaller than the item's weight).
For this case we can show that the best response of $\B$ is again a list strategy where all submitted items are eventually selected (Theorem~\ref{th:bestresponse-list}).

Looking at the bilevel or Stackelberg problem, where $\A$ wants to choose the best possible list, anticipating the best response list of $\B$, it turns out that the decision problem for $\A$ is $\Sigma_2^p$-complete (Theorem~\ref{th:sigma2}).
The equilibria of \ckg{} are also unfavorable (Section~\ref{sec:nash}): a pure Nash equilibrium may not exist. When pure Nash equilibria exist, there may be several, and even the best of them can be arbitrarily worse than the maximum social welfare, i.e., both the price of anarchy and the price of stability are unbounded.

Moving on to an arbitrary but fixed list of $\A$, computing a best response of $\B$ is strongly NP-hard (Theorem~\ref{th:strongNP}) and cannot be approximated in polynomial time (Theorem~\ref{th:noapp}).
However, we give a compact ILP formulation for this problem, whose size is linear in the product of the length of the list of $\A$ and the number of items of $\B$.

In light of these negative results, we consider the natural and realistic situation where $\A$ submits a subset of its items by non-increasing efficiency.
For such a selective greedy list of $\A$, we show that a best response of $\B$ is also a selective greedy list (Theorem~\ref{th:SelGreedy}).
Computing such a response is still weakly NP-hard and inapproximable (Corollary~\ref{cor:selective-respons-nonapprox}), but it can be done by a pseudopolynomial dynamic program (Theorem~\ref{th:dynpro-selective}) or by a more concise ILP model.
In Section~\ref{sec:compres}, we present computational results on instances from the knapsack literature: best responses of $\B$ against selective greedy lists of $\A$ are computed for instances with up to 10000 items within a few seconds, whereas for arbitrary lists of $\A$ the general ILP model solves most instances with 1000 items. We draw some conclusions in Section~\ref{sec:conc}.

\subsection{Formal problem definition}\label{sec:formal}

The game \ckg{} is played by two players $\A$ and $\B$. 
Player~$\A$ has an item set $A := \{a_1, a_2, \ldots, a_{n_A}\}$ while player~$\B$ has item set $B := \{b_1, b_2, \ldots, b_{n_B}\}$. 
Possibly, $n_A\neq n_B$. 
The available resource, i.e., the knapsack capacity, is denoted by $c$. 
Every item $i$ has a profit $p(i)$ and a weight $w(i)$, and, w.l.o.g., $w(i) \le c$. 
We denote the {\em efficiency} of each item $i$ as $e(i) := p(i)/w(i)$.  
We assume that profits, weights and capacity are positive integers and that each player knows the item set of the other player. 
Throughout the paper, strategies are deterministic.

We consider a game which proceeds in consecutive rounds:
in every round each of the two players submits an item for possible inclusion in the knapsack. 
The weight of a submitted item must not exceed the current residual capacity of the knapsack, to avoid meaningless submissions.
We also assume that a player cannot skip a round
and resume submitting later: once a player does not submit an item, it does not submit any item in the remaining rounds. 
Then, a central and neutral decision mechanism selects the item with higher efficiency and puts it into the knapsack. 
We assume that ties are broken in favor of player $\A$. 
If one player has no more items which are feasible for submission, the other player's submission is selected.
Each round ends with the selection of an item and the game ends when there are no more items available for submission. 
The losing item in a round is given back to its player and is available for resubmission in the next rounds.

The payoff or utility of each player, denoted by $\pi(\A)$ (resp.\ $\pi(\B)$) for player $\A$ (resp.\ player $\B$), is given by the sum of the profits of the items selected by the decision mechanism. 
Finally, the maximum social welfare is the maximum total profit that can be obtained from the items of both players with capacity $c$. 
Computing the maximum social welfare amounts to solving the classic knapsack problem with the combined set of items.

\section{List strategies}\label{sec:list-strategies}
First, we show that if player $\B$ has no knowledge about a given strategy followed by player $\A$, then its payoff can be arbitrarily smaller than the largest reachable profit. 

\begin{prop}\label{pr:1}
If player $\B$ has no knowledge of a given strategy of player $\A$, then it can perform arbitrarily badly.
\end{prop}

\begin{proof}
Assume w.l.o.g. that player $\A$ strictly follows a given strategy. 
We construct an instance of the problem to show that if player $\B$ does not know the strategy of player $\A$, then player $\B$ can get a payoff arbitrarily small compared to the best obtainable payoff. 

We consider an arbitrarily large value for the knapsack capacity $c$, four items $a_1$, $a_2$, $a_3$ and $a_4$ for player $\A$ and three items $b_1$, $b_2$ and $b_3$ for player $\B$ with the following entries (items are sorted by non-increasing efficiency): 
\begin{center}	
\begin{tabular}{|l|*{2}{c|} |l|*{2}{c|}} 
        \hline 
            $\A$  & $p(i)$ & $w(i)$  & $\B$&  $p(i)$ & $w(i)$\\\hline	
        $a_1$ & $c^2$ & $c-1$ & $b_1$ &6 & 2\\ \hline
        $a_2$ & 10 & 1 &  $b_2$ & 3 & 1 \\ \hline
        $a_3$ & 2 & 1 & $b_3$ & $c-2$ & $c-2$ \\ \hline
        $a_4$ & 1 & $c-2$ & & & \\ \hline
	\end{tabular}
	\label{tab:Ex_1}
\end{center}
We assume that player $\A$ will submit a different item in each round, following strictly the given sequence. 
If an item does not fit in the current round, $\A$ submits the next item in the sequence. 
$\A$ uses one of the following two sequences $S_1 = (a_3, a_1, a_4, a_2)$ or $S_2 = (a_3, a_2, a_4, a_1)$, but $\B$ does not know these sequences.

If player $\A$ follows $S_1$, then the player submits item $a_3$ in round 1, item $a_1$ in round 2 if there is enough residual capacity or else the next item $a_4$, and so on. If item $a_3$ is accepted in round 1, the sequence $S_1$ ensures the selection of the profitable item $a_1$ for player $\A$ in round 2. 
At that point, no other item can be packed ($w(a_1) + w(a_3) = c$), $\pi(\B) = 0$, and the game ends. 
Suppose now that player $\A$ still plays sequence $S_1$ but item $a_3$ is not accepted in round 1 because player $\B$ submits item $b_2$. 
Then item $a_1$ is selected in round 2 and the game ends. 
So in this case player $\B$ gets a better payoff, i.e. $\pi(\B) = p(b_2)= 3$. However, the best option for player $\B$ against $S_1$ would have been to submit $b_1$ in round 1 and $b_3$ in round 2. 
This strategy induces the selection of both items $b_1$ and $b_3$ as in round 2 player $\A$ has to play $a_4$ ($a_1$ cannot be selected if $b_1$ is packed). 
The game ends and $\pi(\B) = p(b_1) + p(b_3) = c + 4$, which is an arbitrarily larger payoff than the outcome obtained by the other actions of $\B$.

Likewise, consider the case where player $\A$ sticks to sequence $S_2$ and item $a_3$ is not selected in round 1 because player $\B$ submits item $b_1$. 
In round 2 item $a_2$ is selected whatever the choice of player $\B$ is. 
In round 3 the remaining capacity is $c-3$. 
Hence player $\B$ can only submit the (winning) item $b_2$ in round 3 getting a payoff $\pi(\B) = p(b_1) + p(b_2) = 9$. 
But also in this case player $\B$ could get a larger profit by playing item $b_2$ in round 1. In fact this choice induces the selection of item $a_2$ in round 2 and of item $b_3$ in round 3 (against item $a_4$), giving an arbitrarily large payoff $\pi(\B) = p(b_2) + p(b_3) = c + 1$.

Summarizing, if $\B$ submits $b_1$ in the first round, then $\A$ might follow $S_2$ and $\pi(\B) = 9$, although $\pi(\B)=c+1$ would be possible against $S_2$.
If $\B$ submits $b_2$ in the first round, $\A$ may follow $S_1$ and $\pi(\B)=3$, although $\pi(\B)=c+4$ could be obtained against $S_1$.
Submitting $b_3$ in the first round would lead to $\pi(\B)=0$ against $S_1$.
Thus, player $\B$ cannot avoid missing the best possible outcome against the fixed, but unknown strategy of $\A$.
\end{proof}

Given the result of \cref{pr:1}, it seems reasonable to study cases where player $\B$ knows the strategy adopted by player $\A$.  
Since each player may prefer to have some items packed before other items, we focus on the situation where an item is submitted until either it is selected or it is discarded due to the capacity constraint. 
More precisely, we define a {\em list strategy} of a player as the selection of a subset of its items to be submitted in a certain ordering. 
Items in the list are submitted until they are packed or the residual capacity does not permit their insertion in the knapsack. 
In the latter case, the items are discarded from the list.

Note that in the definition of a list strategy we allow the selection of a subset of items and do not require that the submission list contains all items. 
Given a list of player $\A$, we denote the $l$ items in the list as $a_{[1]}, a_{[2]}, \ldots, a_{[l]}$, 
where the square bracket notation $a_{[k]}$ represents the item in set $A$ in position $k$ in the submission ordering.
It will be useful to define \emph{periods} for describing the progress of the game under a list strategy followed by player $\A$. 
More precisely, we call \emph{period $k$} of a game ($k=1,\dots,l$), the part of the game in which $\A$ submits $a_{[k]}$; the period ends when $a_{[k]}$ is
packed or discarded, and it is empty if $a_{[k]}$ does not fit when it is reached in the list.

To increase the chances of selection by the decision mechanism, a player could adopt a list strategy where the items in the list are sorted by non-increasing efficiency. 
In particular, we denote as a \emph{selective greedy strategy} the submission of a given subset of items ordered by non-increasing efficiency. 
The previous definition also includes the strategy, denoted as the \emph{greedy strategy}, that considers the submission of \emph{all items} of a player in non-increasing order of efficiencies.

\medskip
An important aspect concerns the best answer of a player for a known list strategy of the other player. 
In this situation the goal of player $\B$ is to compute a \emph{best response strategy} based on a list strategy of player $\A$, which maximizes the profit obtained by $\B$. 
We can characterize the best response strategy of $\B$ and show that it is again a list strategy containing only items which are packed.

\begin{theo} \label{th:bestresponse-list}
Against any list strategy of $\A$, there exists a best response of $\B$ which is a list strategy in which every submitted item is packed.
\end{theo}

\begin{proof}
Let player $\A$ apply an arbitrary list strategy and $\B$ follow an arbitrary strategy (not necessarily following a list). 
Let $A^*$, resp.\ $B^*$, be the items packed by $\A$, resp.\ $\B$, and let $L^*$ be the list of the items of $B^*$ in the order in which they are packed. 
Then the statement of the theorem follows from the following claim:
If $\B$ submits $L^*$, then $\A$ packs exactly $A^*$ and $\B$ packs exactly $B^*$.

Denote by $G$ the game played with the given strategy of $\B$ and by $G^*$ the game in which $\B$ submits $L^*$. Let $b^1, \dots, b^q$, with $q = |B^*|$, be the items of $B^*$ in the order in which they are packed in $G$. 
Since a player submits the first item of its list that still fits, in $G^*$ the items of $B^*$ can only be packed in the same order.

Recalling the definition of periods for the submission list of $\A$, in both games, every item of $\B$ packed during period $k$ beats
$a_{[k]}$. Let $\beta(k)$, resp.\ $\beta^*(k)$, be the number of items of
$B^*$ packed in $G$, resp.\ $G^*$, until the end of period $k$, with
$\beta(0)=\beta^*(0)=0$. For brevity, let $W(t) := \sum_{i=1}^{t} w(b^i)$ for $t = 0, \dots, q$, and let $A^*_{<k}$ be the set of
items of $A^*$ preceding $a_{[k]}$ in the list of $\A$.
We show by induction on the periods of $\A$ that, for every item $a_{[k]}$ in the list of $\A$,
(a) $a_{[k]}$ is packed in $G^*$ if and only if $a_{[k]} \in A^*$, and
(b) $\beta(k) \le \beta^*(k)$.
Applying this inequality for the last period and 
showing that any items of $B^*$ left when the items of $\A$ are exhausted can also be packed will imply that actually all items of $B^*$ are packed in $G^*$.

Assume that (a) and (b) hold for all periods before $k$. Then, at any moment of period $k$ in $G^*$, the packed items are $A^*_{<k}$ and a prefix of $b^1,\dots,b^q$, which constitutes a subset of $A^* \cup B^*$. 
Since $w(A^*)+w(B^*) \le c$, every item of $A^* \cup B^*$ not yet packed fits into the knapsack. In particular, the item submitted by $\B$ in $G^*$ is always the next item of $B^*$ to be packed, if any.

(a) If $a_{[k]} \in A^*$, then $a_{[k]}$ fits in $G^*$ during the whole
period $k$, as observed above, and therefore it is not discarded; hence it is packed. 

As a contradiction to the claim of the induction, assume now $a_{[k]} \notin A^*$ but $a_{[k]}$ is packed in $G^*$. 
When this happens, $\B$ has packed $b^1,\dots,b^{\beta^*(k)}$ and $a_{[k]}$ fits, i.e.\
$w(A^*_{<k}) + W(\beta^*(k)) + w(a_{[k]}) \le c$.
In $G$, instead, $a_{[k]}$ is discarded when the packed items are
$A^*_{<k}$ and $b^1,\dots,b^{\beta(k)}$, since by definition $\B$ packs
in $G$ exactly the items $b^1,\dots,b^q$, in this order. Hence
$w(A^*_{<k}) + W(\beta(k)) + w(a_{[k]}) > c$, and thus
$\beta(k) > \beta^*(k)$. Since $\beta(k) \le |B^*| = q$, this implies
$\beta^*(k) < q$, so that item $b^{\beta^*(k)+1}$ exists and, in $G^*$,
it is submitted by $\B$ and loses against $a_{[k]}$.
Moreover, the items of $\B$ packed in $G$ during period $k$ are
$b^{\beta(k-1)+1}, \dots, b^{\beta(k)}$. By (b) for period $k-1$ and
since $\beta^*$ is non-decreasing, we have
$\beta(k-1) \le \beta^*(k-1) \le \beta^*(k)$, and $\beta^*(k) < \beta(k)$
as shown above. Hence
$\beta(k-1)+1 \le \beta^*(k)+1 \le \beta(k)$, i.e.\ item
$b^{\beta^*(k)+1}$ is packed in $G$ during period $k$, and thus it beats $a_{[k]}$, a contradiction to the assumption that $a_{[k]}$ is packed in $G^*$.

(b) By the previous analysis, $a_{[k]}$ is either packed in both games or discarded in both
games. If $a_{[k]}$ is packed in both games and $\beta(k) > \beta^*(k)$, we
obtain the same contradiction as in (a): $b^{\beta^*(k)+1}$ is packed in
$G$ during period $k$, hence it beats $a_{[k]}$, whereas it is the item
submitted by $\B$ when $a_{[k]}$ is packed in $G^*$.
If $a_{[k]}$ is discarded in both games, then, as long as $a_{[k]}$ fits,
$\B$ cannot lose a round against $a_{[k]}$, since otherwise $a_{[k]}$
would be packed. Thus, in both games $\B$ keeps packing its next items of
$B^*$ until $a_{[k]}$ does not fit anymore, i.e.\
\[
\beta(k) = \min\{\gamma \ge \beta(k-1) : w(A^*_{<k}) + W(\gamma) + w(a_{[k]}) > c\},
\]
and analogously for $\beta^*(k)$ with $\beta^*(k-1)$ in place of $\beta(k-1)$. 
Let
$\bar\gamma := \min\{\gamma : w(A^*_{<k}) + W(\gamma) + w(a_{[k]}) > c\}$, which exists (possibly equal to 0) since $a_{[k]}$ is discarded. 
Since $W$ is non-decreasing, the condition holds exactly
for $\gamma \ge \bar\gamma$, and $\bar\gamma$ is the same in both games.
Hence, using the induction hypothesis $\beta(k-1) \le \beta^*(k-1)$ for period $k-1$, we
obtain $\beta(k) = \max\{\beta(k-1), \bar\gamma\} \le
\max\{\beta^*(k-1), \bar\gamma\} = \beta^*(k)$.

By (a), $\A$ packs exactly $A^*$ in $G^*$. As observed above, the items
packed in $G^*$ always form a subset of $A^* \cup B^*$, so no item of
$L^*$ is ever discarded. Hence, once the list of $\A$ is exhausted, the
items of $L^*$ not yet packed are packed without competition, and $\B$
packs exactly $B^*$. Applying this to an optimal strategy of $\B$ proves
the theorem.
\end{proof}

Note that the knowledge of the opponent's list strategy is crucial for determining a best response.
To illustrate this fact, we consider the situation where $\A$ follows a selective greedy strategy that is unknown to $\B$, but $\A$ has to show its submitted item in each round before $\B$ decides on its submission.
Player $\B$ is allowed to react to this information in the following way: an item submitted by $\B$ remains submitted until it is packed or discarded, and only then $\B$ chooses its next item of its submission list, based on the items of $\A$ revealed so far.
An easy example extends \cref{pr:1} and shows that, even with this partial knowledge, player $\B$ may obtain a payoff arbitrarily smaller than the best obtainable one.

\begin{examp}\label{ex:myopic-bestresponse}
Consider the following instance with capacity $c \ge 6$.
\begin{center}
	\begin{tabular}{|l|*{2}{c|} |l|*{2}{c|}} 
        \hline 
            $\A$  & $p(i)$ & $w(i)$  & $\B$&  $p(i)$ & $w(i)$\\\hline	
        $a_1$ & 8 & 2 & $b_1$ & 5 & 1\\ \hline
        $a_2$ & 3 & 1 &  $b_2$ & $2(c-3)$ & $c-3$ \\ \hline
        $a_3$ & $3(c-2)$ & $c-2$ & &  &  \\ \hline
	\end{tabular}
	\label{tab:Ex_2}
\end{center}

\noindent
The items sorted by non-increasing efficiency are $b_1$, $a_1$, $a_2$ and $a_3$ (both with efficiency $3$), and $b_2$.
$\A$ follows one of the two selective greedy lists
$(a_1, a_2, a_3)$ and $(a_1, a_3)$, but $\B$ does not know which one. 
In both cases $\A$ submits $a_1$ in the first round and $\B$ can react. 
However, $\B$ does not know whether $\A$'s list will continue with $a_2$ or $a_3$.
If $\B$ submits $b_1$ in the first round, $b_1$ is packed and then $a_1$ is packed in the second round, since it beats $b_2$. 
If $\A$ follows the list $(a_1, a_2, a_3)$, in the third round item $a_2$ is revealed to $\B$, is packed, and $b_2$ does not fit anymore, so that $\pi(\B) = 5$. 
However, submitting $b_2$ from the beginning would yield $\pi(\B) = 2(c-3)$: items $a_1$ and $a_2$ are packed, $a_3$ does not fit anymore, and $b_2$ is packed in the third round.

If instead $\B$ submits $b_2$ in the first round, $a_1$ is packed. 
Now, if $\A$ sticks to the list $(a_1, a_3)$, item $a_3$ then beats $b_2$ and fills the knapsack, so that $\pi(\B) = 0$. 
However, submitting $b_1$ and then $b_2$ yields
$\pi(\B) = 5 + 2(c-3)$: after $b_1$ and $a_1$ are packed, $a_3$ does not fit anymore and $b_2$ is packed.

Hence, whatever its first submission, $\B$ obtains a payoff arbitrarily smaller than the best obtainable one against one of the two lists.
\end{examp}

\cref{ex:myopic-bestresponse} shows that knowing the item submitted by $\A$ at the beginning of each round does not prevent $\B$ from obtaining a payoff arbitrarily smaller than the best obtainable one.
However, if the full submission list of $\A$ is known at the beginning of the game, then a best response of $\B$ can be computed based on the characterization given in \cref{th:bestresponse-list}, as discussed in the following sections. 

\subsection{The strategy of player $\A$}\label{sec:bilevel}

The freedom of decision for player $\A$ in which order to submit its selected items gives an advantage over the ordering prescribed in the selective greedy strategy.
This is illustrated by the following example.

\begin{examp}\label{ex:leaderNoGreedy}
Consider the following instance with capacity $c = 10$.
\begin{center}
\begin{tabular}{|c|c|c|c||c|c|c|c|}
\hline
$\A$ & $p(i)$ & $w(i)$ & $e(i)$ & $\B$ & $p(i)$ & $w(i)$ & $e(i)$ \\
\hline
$a_1$ & 20 & 1  & 20 & $b_1$ & 20 & 2 & 10 \\ \hline
$a_2$ & 50 & 10 &  5 & $b_2$ & 36 & 9 &  4 \\ \hline
$a_3$ & 14 &  7 &  2 &       &   &   &    \\ \hline
\end{tabular}
\end{center}
Assume that $\A$ submits the list $(a_2, a_1, a_3)$, which is not selective
greedy. Item $b_2$ loses against $a_2$, which fills the knapsack.
Therefore, the only way for $\B$ to obtain a positive payoff is to submit
$b_1$, which beats $a_2$ and is packed. Then $a_2$ does not fit anymore and
is discarded, and $\A$ packs $a_1$ and $a_3$, since $a_1$ beats every item
of $\B$ and $b_2$ does not fit into the residual capacity $8$.
The best response of $\B$ yields $\pi(\B) = 20$ and $\pi(\A) = 34$.

Assume now that $\A$ applies a selective greedy strategy. If the list
contains $a_1$, then $a_1$ is packed first, since it beats every item of
$\B$, and $a_2$ does not fit anymore. The best response of $\B$ is to
submit $b_2$, which beats $a_3$  (if submitted) and fills the knapsack, yielding
$\pi(\B) = 36$ and $\pi(\A) = 20$. If the list does not contain $a_1$, then
$\pi(\A) \le 14$: for the list $(a_2, a_3)$, $\B$ submits $b_1$, $a_2$ is
discarded and only $a_3$ is packed, while all other lists yield an even
smaller payoff for $\A$.
Hence, anticipating the best response of $\B$, player $\A$ obtains
$\pi(\A) = 34$ with a non-greedy list, whereas every selective greedy list
yields $\pi(\A) \le 20$.
\end{examp}

Based on the insights of \cref{ex:leaderNoGreedy} one can ask what the best strategy of $\A$ might be, given that $\B$ will react by a best response.
This implies a bilevel setting, which is not present in the actual definition of \ckg.
However, it is interesting to consider the \emph{Stackelberg} version of \ckg, where player $\A$ acts as a leader: it chooses a list strategy anticipating that player $\B$ will play a best response against it.
Since $\B$ may have several best responses, which differ in the payoff of $\A$, we consider the pessimistic and the optimistic version of the problem.

\medskip\noindent
\textsc{Bilevel-}\ckg. \emph{Instance:} item sets $A$ and $B$, capacity $c$, integer $Q$.\\
\emph{Question (pessimistic version):} Is there a list strategy $L_\A$ of $\A$ such that $\pi(\A) \ge Q$ for \emph{every} best response of $\B$ against $L_\A$?\\
\emph{Question (optimistic version):} Is there a list strategy $L_\A$ of $\A$ such that $\pi(\A) \ge Q$ for \emph{some} best response of $\B$ against $L_\A$?

\medskip
We can show a strong hardness result in the second level of the polynomial hierarchy, namely $\Sigma_2^p$-completeness for the associated decision problem.
We reduce from the \textsc{Subset-Sum-Interval} problem, which is $\Sigma_2^p$-complete \cite{EgWo13} and was also used in \cite{CaCaLoWo14} for very different types of bilevel knapsack problems.

\medskip\noindent
\textsc{Subset-Sum-Interval}. \emph{Instance:} positive integers $q_1,\dots,q_k$, positive integers $R$ and $r$ with $r \le k$.\\
\emph{Question:} Is there an integer $S$ with $R \le S \le R+2^r-1$ such that $S \neq \sum_{j \in J} q_j$ for every $J \subseteq \{1,\dots,k\}$?

\begin{theo}\label{th:sigma2}
Both versions of \textsc{Bilevel-}\ckg\ are $\Sigma_2^p$-complete.
Hardness holds even if $\A$ is restricted to selective greedy strategies, both if $\B$ is restricted to list strategies and if $\B$ may use arbitrary strategies.
\end{theo}

\begin{proof}
Clearly, for given strategies of the two players the game lasts at most $n_A+n_B$ rounds and its outcome can be computed in polynomial time.
Against a fixed list of $\A$, also an arbitrary strategy of $\B$ is described by the sequence of its at most $n_A+n_B$ submissions.

Denoting by $\sigma^*_\B$, $\sigma_\B$ and $\sigma'_\B$ strategies of $\B$, the pessimistic version asks whether
\[
\begin{aligned}
\exists (L_\A, \sigma^*_\B) \ \forall (\sigma_\B, \sigma'_\B): \quad
& \pi_\B(L_\A,\sigma^*_\B) \ge \pi_\B(L_\A,\sigma'_\B) \\
\text{and} \quad & \big(\pi_\B(L_\A,\sigma_\B) < \pi_\B(L_\A,\sigma^*_\B) \ \ \text{or} \ \ \pi_\A(L_\A,\sigma_\B) \ge Q\big),
\end{aligned}
\]
and the optimistic version asks whether 
\[
\exists (L_\A, \sigma_\B) \ \forall \sigma'_\B: \quad
\pi_\B(L_\A,\sigma_\B) \ge \pi_\B(L_\A,\sigma'_\B) \ \ \text{and} \ \ \pi_\A(L_\A,\sigma_\B) \ge Q.
\]
In both cases the inner conditions
can be evaluated in polynomial time, hence both versions belong to $\Sigma_2^p$.

\medskip
To show hardness we take a given instance of \textsc{Subset-Sum-Interval} and define the following instance of \textsc{Bilevel-}\ckg.
Let $\Sigma := \sum_{j=1}^k q_j$ and $K := R + 2^r$.
We define the capacity $c := (r+1)K - 1$, the profit $P := (K+2^r)(2\Sigma+K+2)$ and $Q := rP + 1$.
W.l.o.g.\ we assume $q_j < K$ for all $j$, since larger numbers cannot appear in a subset sum in the interval $[R, K-1]$.
Player $\A$ owns the \emph{heavy items} $\alpha_i$, $\beta_i$, $i=0,\dots,r-1$, and item $z$:
\[
w(\alpha_i) = K + 2^i, \quad w(\beta_i) = K, \quad p(\alpha_i) = p(\beta_i) = P, \qquad w(z) = p(z) = 1.
\]
Player $\B$ owns the \emph{number items} $n_j$, $j=1,\dots,k$, and the \emph{blocker item} $y$:
\[
w(n_j) = q_j, \quad p(n_j) = 2q_j, \qquad w(y) = K, \quad p(y) = 2\Sigma + K + 1.
\]
All data can be encoded in polynomial length.
For every heavy item $h$ we have $e(h) \ge P/(K+2^r) = 2\Sigma+K+2 > \max\{2, e(y)\}$, since $e(y) \le 2\Sigma+K+1$.
Moreover, $e(n_j) = 2 > 1 = e(z)$ and $e(y) > 1 = e(z)$.
Hence, every heavy item beats every item of $\B$, and every item of $\B$ beats $z$.
Since $(r+1)K > c$, we observe:

(R) At most $r$ heavy items are packed and $r$ heavy items cannot be packed together with $y$.

($\Leftarrow$) Let $S^*$ be a solution of the \textsc{Subset-Sum-Interval} instance and let $E := R + 2^r - 1 - S^* \in \{0,\dots,2^r-1\}$ with binary representation $E = \sum_{i \in I} 2^i$, where index set $I$ encodes the value of $E$.
Player $\A$ submits $h_0,\dots,h_{r-1}$ with $h_i := \alpha_i$ for $i \in I$ and $h_i := \beta_i$ otherwise, sorted by non-increasing efficiency, followed by $z$.
This is a selective greedy strategy, since $z$ has the smallest efficiency.
The heavy items have total weight $rK + E \le c$ and beat every item of $\B$, so they are packed in the first $r$ rounds, whatever $\B$ does.
Then the residual capacity is $c - rK - E = K - 1 - E = S^*$.
Item $y$ does not fit, since $K > S^*$, so $\B$ can only pack number items.
Item $z$ could be discarded only if the number items packed while $z$ is submitted had total weight exactly $S^*$, which is impossible.
Thus $z$ is eventually packed and $\pi(\A) = rP + 1 = Q$ against every strategy of $\B$, in particular against every best response.

($\Rightarrow$) Let $L_\A$ be a list of $\A$ and let $\sigma_\B$ be a best response of $\B$ such that $\pi(\A) \ge Q$ in the resulting game $\Gamma$; such a pair exists in both versions of the problem.

(1) By (R) and since the only other item of $\A$ has profit $1 < P$, $\A$ packs in $\Gamma$ exactly $r$ heavy items, denoted by $H$, and item $z$.
By (R), $y$ is not packed in $\Gamma$, hence $\pi_\B(\Gamma) \le 2\Sigma < p(y)$.

(2) An item of $\B$ can be packed only in a round in which $\A$ submits $z$ or in which the list of $\A$ is exhausted.
Indeed, $\A$ submits a heavy item only if it fits, and then it wins.

(3) All $r$ items of $H$ precede $z$ in $L_\A$.
Assume otherwise, that at most $r-1$ heavy items were packed when $z$ is submitted for the first time.
By (2), at that point no item of $\B$ is packed.
Hence, the residual capacity is at least $c - (r-1)K - (2^r-1) = K + R \ge K$, and it is at least as large in all previous rounds.
Consider the list $(y)$ for $\B$.
Up to this round, $y$ fits and loses against every heavy item.
So nothing of $\B$ is packed and $\A$ behaves as in $\Gamma$, since its behavior depends only on the residual capacity.
In the first round in which $z$ is submitted, $y$ beats $z$ and is packed, hence $\pi(\B) \ge p(y) > \pi_\B(\Gamma)$ by (1), which is a contradiction to $\sigma_\B$ being a best response.
Therefore, all items of $H$ precede $z$ in $L_\A$.

(4) By (2) and (3), when $z$ is submitted for the first time the packed items are exactly the items of $H$.
Since $H$ contains every $\alpha_i$ at most once, let $F := \sum_{i:\, \alpha_i \in H} 2^i \in \{0,\dots,2^r-1\}$, and the residual capacity is $S := c - w(H) = K - 1 - F$, with $R \le S \le R + 2^r - 1$.

(5) Now we can show that the value $S$ fulfills the condition of \textsc{Subset-Sum-Interval}.
Assume otherwise that $S=\sum_{j \in J} q_j$ for some $J \subseteq \{1,\dots,k\}$.
Let $\B$ submit the list of the items $n_j$, $j \in J$.
As in (3), the game proceeds as in $\Gamma$ until $z$ is submitted for the first time.
Then every $n_j$, $j \in J$, beats $z$ and fits, so all $n_j$ are packed, the residual capacity drops to $0$ and $z$ is discarded.
This yields $\pi(\B) \ge 2S$.
In $\Gamma$, instead, $H$ and $z$ are packed and $y$ is not, so the number items packed by $\B$ have total weight at most $c - w(H) - 1 = S - 1$ and $\pi_\B(\Gamma) \le 2(S-1)$.
This contradicts that $\sigma_\B$ is a best response.
Therefore, $S\neq\sum_{j \in J} q_j$ for all $J \subseteq \{1,\dots,k\}$ and $S$ is a solution of the \textsc{Subset-Sum-Interval} instance.

The alternative strategies of $\B$ used in (3) and (5) are list strategies, while $\sigma_\B$ was arbitrary.
Thus the argument holds for both strategy spaces of $\B$.
Moreover, the list of $\A$ in ($\Leftarrow$) is selective greedy, which proves the last claim.
\end{proof}

Based on the strong negative result of \cref{th:sigma2} we will concentrate on the computation of a best response strategy of player $\B$ for a given list strategy of $\A$, without questioning the underlying rationale of $\A$'s list.

\subsection{Nash equilibria}\label{sec:nash}

To gain further insights on the game, in this section we investigate the existence of a Pure Nash Equilibrium (PNE). For the definition of PNE, we can either consider the domain of arbitrary list strategies for each agent, or the restriction to the set of selective greedy strategies, consisting of a subset of items submitted in non-increasing order of efficiencies. 
It can be shown that in both cases the existence of a PNE is not guaranteed.

\begin{prop}\label{prop:noPNE}
There are instances of \ckg\ without a PNE, both if the players can apply arbitrary lists and if they are restricted to selective greedy strategies.
\end{prop}

\begin{proof}
Consider the following instance with capacity $c = 9$.
\begin{center}
	\begin{tabular}{|l|*{2}{c|} |l|*{2}{c|}} 
        \hline 
            $\A$  & $p(i)$ & $w(i)$  & $\B$&  $p(i)$ & $w(i)$\\\hline	
        $a_1$ & 20 & 7 & $b_1$ & 6 & 2 \\ \hline
        $a_2$ & 16 & 5 & $b_2$ & 11 & 4 \\ \hline
              &    &   & $b_3$ & 10 & 3 \\ \hline
	\end{tabular}
\end{center}
The items sorted by non-increasing efficiency are $b_3, a_2, b_1, a_1, b_2$.
Player $\A$ has $5$ list strategies and player $\B$ has $16$ (including the empty list).
Table~\ref{tab:noPNE} in \ref{app:noPNE} reports the payoffs of all $80$ pairs of list strategies, and Table~\ref{tab:noPNEgreedy} restricts them to selective
greedy strategies. 
In both tables no entry corresponds to a pair of mutual
best responses, hence no PNE exists in either strategy space.

The underlying reason is a cycle of profitable deviations. Since
$w(a_1)+w(a_2) > c$, player $\A$ packs at most one item. If $\A$ aims at
$a_1$, player $\B$ submits $b_1$ and then $b_3$, which beat $a_1$ and push
it out of the knapsack, so that $\B$ packs all its items. Then $\A$ prefers to
start with $a_2$, which is packed against every strategy of $\B$. Against
this, the best response of $\B$ is to submit $b_2$ first, which is packed
after $a_2$. But then $\A$ prefers $a_1$, which beats $b_2$ and is packed.
\end{proof}
We can also show that there are instances of the game with more than one PNE.

\begin{prop}\label{th:twoPNE}
    There are instances of \ckg, even restricted to selective greedy strategies, where more than one PNE exists.
\end{prop}

\begin{proof}
We consider the following instance with capacity $c = 8$.
\begin{center}
	\begin{tabular}{|l|*{2}{c|} |l|*{2}{c|}} 
        \hline 
            $\A$  & $p(i)$ & $w(i)$  & $\B$&  $p(i)$ & $w(i)$\\\hline	
        $a_1$ & 15 & 4 & $b_1$ & 9 & 3\\ \hline
        $a_2$ & 15 & 5 &  $b_2$ & 6 & 2 \\ \hline
         & & & $b_3$ & 5 & 2 \\ \hline
	\end{tabular}
	\label{tab:Ex_5}
\end{center}

All items of player $\A$ win against all items of  player $\B$. 
If player $\A$ follows the strategy $(a_1)$  then the best response strategy of $\B$  would be $(b_2, b_3)$ gaining a profit of $11$.
There is no incentive for $\A$ to deviate from this strategy.

If $\A$ sticks to strategy $(a_2)$, then the best response strategy of $\B$  would be $(b_1)$ gaining a profit of $9$. 
Again, no deviation can improve this payoff and all involved strategies are selective greedy strategies.
\end{proof}

\medskip
In contexts with strategically interacting players, the difference between a centralized social welfare maximization and the outcome of individual strategies is usually investigated by the price of anarchy and price of stability.
The price of anarchy, resp.\ stability, is defined as the ratio between the maximum welfare solution value and the total players' profit in the worst PNE, resp.\ best PNE.

\medskip
When at least one PNE exists, we can show that the price of anarchy and the price of stability cannot be bounded by any constant.

\begin{prop}
\label{PoA}
The price of anarchy and the price of stability of \ckg\ can be arbitrarily large. 
\end{prop} 

\begin{proof} 
We consider the following instance: Player $\A$ has only one item $a_1$ with $p(a_1) = 5$, $w(a_1)  = 2$, and player $\B$ has two items $b_1$ and $b_2$ with  $p(b_1) = 2$, $w(b_1) = 1$, $p(b_2) = c-1$, $w(b_2) = c-1$, with $c$ arbitrarily large. 
Since $e(a_1) = 5/2 > e(b_1) = 2 > e(b_2) = 1$, item $a_1$ beats every item of $\B$.
Hence the list $(a_1)$ yields $\pi(\A) = 5$ against every list of $\B$, whereas the
empty list yields $\pi(\A) = 0$, so $(a_1)$ is the unique best response of $\A$.
After $a_1$ is packed, the residual capacity is $c-2 < w(b_2)$, so $b_2$ cannot be
packed anymore, and the best responses of $\B$ are exactly the lists containing $b_1$.
Therefore, every PNE consists of $\A$ submitting the list $(a_1)$ and $\B$ submitting
a list containing $b_1$.
In every PNE, only items $a_1$ and $b_1$ are packed, hence we have
$\pi(\A) = p(a_1) = 5$ and $\pi(\B) = p(b_1) = 2$, and the corresponding social welfare
is $\pi(\A) + \pi(\B) = 7$.
The maximum social welfare is given by selecting items $b_1$ and $b_2$ and thus is equal to $c+1$.
This shows that both the price of anarchy and the price of stability can be arbitrarily large.    

Note that this argument does not rely on a restriction to selective greedy strategies.
\end{proof}

\section{Arbitrary submission list of $\A$}
\label{sec:responsearbitrary}
The computation of the best response of player $\B$ against an arbitrary list strategy of player $\A$ is a computationally difficult problem as shown by the following two theorems.

\begin{theo}\label{th:strongNP}
If player $\A$ applies an arbitrary list strategy, computing a best response of player $\B$ is strongly NP-hard.
\end{theo}

\begin{proof}
We reduce from 3-Partition, which is strongly NP-complete \cite{GJ79}:
given $3m$ positive integers $s_1,\dots,s_{3m}$ with $\sum_{i=1}^{3m} s_i = mT$ and $T/4 < s_i < T/2$ for all $i$, decide whether they can be partitioned into $m$ triples, each with sum equal to $T$.

We define an instance of \ckg\ based on parameters $m$ and $T$ and the values $s_1,\dots,s_{3m}$.
Let auxiliary parameters be $L := mT+1$ and $\sigma_k := k(L+T) - L$ for $k=1,\dots,m$.
Then we set the capacity as $c := m(L+T)$
and specify the following items of player $\A$ (profits are defined by $p(i)=e(i) \cdot w(i)$):
\begin{align*}
w(x_k) &= c - \sigma_k + 1, & e(x_k) &= 3, & k&=1,\dots,m,\\
w(g_k) &= c - \sigma_k,     & e(g_k) &= 1, & k&=1,\dots,m,\\
w(z)   &= L,                & e(z)   &= 5. &&
\end{align*}
Player $\B$ has two types of items:
There are $3m$ so-called \emph{number items} $n_1,\dots,n_{3m}$ with $w(n_i) = s_i$ and
$e(n_i) = 4$, and $m$ identical \emph{key items} $d_1,\dots,d_m$ with $w(d_k) = L$ and $e(d_k) = 2$, $k=1,\ldots, m$.

In the game player $\A$ submits its items in the list $(x_1, g_1, x_2, g_2, \dots, x_m, g_m, z)$.
Denoting by $V$ the total weight packed at a given moment of the game, item $x_k$ fits into the knapsack if and only if $w(x_k) =  c - \sigma_k + 1 \leq c- V \Leftrightarrow V \leq \sigma_k -1$.
Analogously, item $g_k$ fits if and only if $V \leq \sigma_k$.

Let $\Pi$ be the total profit of all items in $B$. 
We show that $\B$ can reach $\pi(\B) = \Pi$, i.e.\ $\B$ can pack all its items, if and only if the 3-Partition instance is a YES-instance.

($\Leftarrow$) Let $G_1,\dots,G_m$ be the triples of a feasible partition.
Player $\B$ submits the list consisting of the number items in $G_1$ (in any order), then $d_1$, then the items in $G_2$, then $d_2$, and so on up to $d_m$.
We will show by induction on $k$ the claim that when $\A$ starts submitting $x_k$ we have $V = (k-1)(T+L)$ and no item of $\A$ was packed so far.
The claim trivially holds for $k=1$.
Assume that the claim is true for $k-1$, i.e., in the first submission of $x_{k-1}$ we have $V=(k-2)(T+L)$ and no item of $\A$ was packed. 
Thus, $V$ arises from the items in $G_1, \ldots, G_{k-2}$ and $d_1, \ldots, d_{k-2}$ all packed by $\B$.
Now, $\B$ submits the three items of $G_{k-1}$ winning against $x_{k-1}$ and reaching $V=(k-2)(T+L)+T$.
This means that $V = \sigma_{k-1} = (k-1)(T+L)-L$ and $x_{k-1}$ has to be discarded, while $g_{k-1}$ can be submitted by $\A$.
Since $g_{k-1}$ loses against $d_{k-1}$ submitted by $\B$ after $G_{k-1}$, we reach $V= \sigma_{k-1}+L=(k-1)(T+L)$ and $g_{k-1}$ must be discarded.
Now $x_k$ can be submitted (we have $V \leq \sigma_k -1$) and $V$ fulfills the claim of the induction.

For $k=m$, the items in $G_m$ are packed, $x_m$ is discarded and $d_m$ is packed which gives $V=m(L+T)=c$. 
Therefore, $\B$ has packed all its items consuming all the capacity and $z$ has to be discarded.

($\Rightarrow$) Assume that $\B$ packs all its items.
We show the following sequence of facts.

(i) No item of $\A$ is packed: every item in $A$ has weight at least $L > mT$, while the key items alone occupy $mL = c - mT$.

(ii) All key items are packed while some $g_k$ is submitted by $\A$.
Indeed, a key item submitted against $x_k$ or $z$ would lose and this item would be packed, contradicting (i).
Moreover, a key item cannot be submitted after the list of $\A$ is exhausted, because when the last item $z$ is considered, it would win against every item of $\B$.
Therefore, $z$ cannot be submitted and the residual capacity at that point must be less than $L$ which also eliminates the key items from being submitted.

(iii) If $g_k$ is submitted by $\A$, then $V = \sigma_k$ at that moment:
by (i), $x_k$ was discarded, which implies $V \ge \sigma_k$,
while $g_k$ fits only if $V \le \sigma_k$. 
As a consequence, the first item packed while $g_k$ is submitted raises $V$ above $\sigma_k$ and $g_k$ is discarded. 
Hence,  at most one key item is packed while $g_k$ is submitted, and if so, it is the only item of $\B$ packed in that phase.

(iv) By (ii) and (iii), since there are $m$ key items and $m$ items $g_k$, every $g_k$ is submitted with $V = \sigma_k$, and exactly one key item is packed against it, which yields $V = \sigma_k + L$. 
Between the packing of the key item against $g_{k-1}$ and the submission of $g_k$, the only item of $\A$ in the list is $x_k$, hence every item packed in this phase is packed while $x_k$ is submitted; 
by (ii), these are number items, with total weight $\sigma_k - \sigma_{k-1} - L = T$.
For $k=1$ this weight is $\sigma_1 = T$. 
Since $\sum_{i=1}^{3m} s_i = mT$, the number items are partitioned into $m$ sets with sum $T$ each, and by $T/4 < s_i < T/2$ every set is a triple.

Thus the value of a best response of $\B$ equals $\Pi$ if and only if the 3-Partition instance is a YES-instance. 
\end{proof}

As a consequence of \cref{th:strongNP}, there is no pseudopolynomial algorithm computing a best response of $\B$ against an arbitrary list strategy of $\A$ (unless $P=NP$).
Note that the list of $\A$ in the above reduction is not sorted by non-increasing efficiency. 
This is essential: As it will be shown in Section~\ref{sec:responseselective}, if $\A$ applies a selective
greedy strategy, a best response of $\B$ can be computed in $O(nc + n\log n)$ time.

We prove here that actually no polynomial time approximation algorithm with a bounded performance ratio exists for the best response of player $\B$.
\begin{theo}\label{th:noapp}
There is no polynomial time approximation algorithm with a bounded performance ratio for the solution value of player $\B$ against an arbitrary list strategy of player $\A$, unless $P=NP$.
\end{theo}

\begin{proof}
The theorem is proved by reduction from the {\sc Partition} problem,
a well-known NP-complete problem where a set $N$ of integer numbers
$k_j$, $j= 1,\dots,n$, is given with an even sum equal to $2K$ for some
$K > 0$, i.e.\ $\sum_{j=1}^{n} k_{j} = 2K$.
{\sc Partition} asks whether there exists a subset $I \subseteq \{1, \dots, n\}$ such
that $\sum_{j \in I} k_{j} = K$.

We build an instance of \ckg\ with capacity $c= MK + K$, where $M \geq 2$ is an integer to be fixed later.
Player $\A$ owns a single item $a_1$ and player $\B$ owns items $b_1, \dots, b_{n+1}$, with:
   \begin{align*}
   p(b_j) &= w(b_j) = k_j, \quad j=1, \dots, n,\\
   p(a_1) &= MK, \quad w(a_1) = MK + 1,\\
   p(b_{n+1}) &= MK - 1, \quad w(b_{n+1}) = MK.
   \end{align*}
We have $e(b_1)=\ldots=e(b_n)=1 > e(a_1) > e(b_{n+1})$.
Note that the list of $\A$ consists of the single item $a_1$, so $\A$
applies a greedy strategy.

Since $e(b_{n+1}) < e(a_1)$, item $b_{n+1}$ cannot be packed as long as
$a_1$ is submitted. Let $\omega$ denote the total weight of items $b_1, \dots, b_{n}$
packed before $a_1$ is packed or discarded.

If $\omega \le K-1$, then $a_1$ fits into the knapsack until the end of its
submission and is packed. The residual capacity becomes at most $K-1$,
so item $b_{n+1}$ cannot be inserted in the knapsack.
Correspondingly we have $\pi(\B) \leq K - 1$.

If instead $\omega \geq K$, then item $a_1$ cannot be packed and is discarded.
Item $b_{n+1}$ fits only if the total weight packed before its insertion
is at most $K$. Hence, if $\omega \geq K +1$, item $b_{n+1}$ is not selected
and $\pi(\B) \leq 2K$. Else if $\omega = K$, item $b_{n+1}$ can also be
selected and $\pi(\B) = MK + K - 1$.
Clearly, $\omega = K$ is possible if and only if the instance of
{\sc Partition} is a YES-instance.

Summarizing, if the instance of {\sc Partition} is a YES-instance, the
optimal solution value of $\B$ is $MK + K - 1$; otherwise, it is at most
$2K$. Assume that there exists a polynomial time approximation algorithm
with performance ratio $\rho \in (0,1]$ and set
$M := \lceil 2/\rho \rceil + 1$, which is a constant for fixed $\rho$.
Then $\rho\,(MK + K - 1) > 2K$, i.e.\ for a YES-instance the algorithm
must output a solution value greater than $2K$, while for a NO-instance
it outputs a solution value at most $2K$.
Therefore, such an approximation algorithm would decide {\sc Partition}
in polynomial time, contradicting the assumption
$P\neq NP$.
\end{proof}

Given the negative complexity results of \cref{th:strongNP} and \cref{th:noapp}, one could try to facilitate the task of player $\B$ by restricting its response to a selective greedy strategy.
However, the following \cref{prop:greedyRatio} shows that such a restriction may incur an arbitrarily large loss for $\B$ compared to an arbitrary best response strategy.

\begin{prop}\label{prop:greedyRatio}
If player $\A$ applies an arbitrary list strategy, the ratio between the
payoff of a best response of $\B$ and the payoff of a best selective
greedy strategy of $\B$ can be arbitrarily large.
\end{prop}

\begin{proof}
We make use of the instance of \ckg\ introduced in the proof of \cref{th:strongNP}.
We choose $m\geq 3$ and set $T=1$.
Thus, we have $L:=m+1$, $c:=m(L+1)$ and $\sigma_k:=k(L+1)-L$.
Different from \cref{th:strongNP}, we have only $m$
values with $s_k=1$, i.e., the weight of all $m$ number items is $w(n_k)=1$.
The items and submission list of player $\A$ are similar to the proof of \cref{th:strongNP} and $V$ denotes the total weight packed at the current stage of the game.
As before, we have $V \leq \sigma_k-1$ ($V\leq \sigma_k$) if item $x_k$ ($g_k$) fits into the knapsack.

If $\B$ submits the list $(n_1, d_1, n_2, d_2, \dots, n_m, d_m)$, the same argument as in the proof of \cref{th:strongNP}, with $G_k = \{n_k\}$, shows that $\B$ packs all its items, hence $\pi(\B) = 4m + 2mL = 2m^2 + 6m$.

Consider now a selective greedy strategy of $\B$. 
Since $e(n_k) > e(d_k)$, its list consists of $s$ number items followed by $t$ key items, for some $0 \le s,t \le m$. 
Number items beat all items of $\A$ except $z$, while key items beat only the items $g_k$.

If $s=0$ and $t \ge 1$, the first key item loses against $x_1$, which fits
and fills the knapsack, since $w(x_1) = c$. Hence $\pi(\B) = 0$.
If $s=1$, the number item is packed and $V = 1 = \sigma_1$, so $x_1$ is discarded and $g_1$ fits. 
Then either $t=0$ and $\pi(\B)= 4$ or there is $t \ge 1$.
In the latter case, the first key item beats $g_1$ and is packed, which yields $V = L+1$, so that $g_1$ is discarded. 
Then $x_2$ fits, since $\sigma_2 - 1 = L+1$. 
Hence, any further key item loses against $x_2$, which is packed and fills the knapsack, since $w(x_2) = c - L - 1$.
Thus, for $s=1$ and $t\geq 1$ we reach $\pi(\B) = 4 + 2L$.

If $s \ge 2$, item $x_1$ is discarded after the first number item, and the second number item beats $g_1$, which is then discarded since $V = 2 > \sigma_1$. 
Since $V \le s \le m < \sigma_2 - 1$, item $x_2$ fits while all remaining number items are packed. 
If $t \ge 1$, the first key item loses against $x_2$, which is packed. 
The residual capacity becomes $c - s - w(x_2) = L + 1 - s < L$, so no key item fits anymore. 
Therefore $\pi(\B) = 4s \le 4m$.

Summarizing, every selective greedy strategy of $\B$ yields
$\pi(\B) \le \max\{4m,\, 4+2L\} = 4m$, since $2L + 4 = 2m + 6 \le 4m$ for $m \ge 3$. 
The ratio between the two payoffs is at least $(2m^2+6m)/(4m) = (m+3)/2$, which is unbounded for $m \to \infty$.
\end{proof}
For an arbitrary submission list of $\A$, a best response of $\B$ can be computed by means of an ILP model. 
Regarding \cref{prop:greedyRatio}, the model must allow $\B$ to submit its items in any order.
Based on \cref{th:bestresponse-list}, we can restrict our attention to submission lists of $\B$ in which every submitted item is eventually packed. 
Hence, the list of $\B$ coincides with the order in which its items are packed.

As before, we consider the $l$ periods implied by the submission list of $\A$ and add period $l+1$, which starts when the list of $\A$ is exhausted. 
An item of $\B$ packed in period $k \le l$ must beat $a_{[k]}$, so we define
$P_k := \{ j : e(b_j) > e(a_{[k]}) \}$ for $k=1,\dots,l$ and
$P_{l+1} := \{1,\dots,n_B\}$. We introduce the following variables:
binary variables $x_{kj}$, $k=1,\dots,l+1$, $j \in P_k$, equal to one iff
item $b_j$ is packed in period $k$;
binary variables $v_{kj}$, $k=1,\dots,l$, $j \in P_k$, equal to one iff
$b_j$ is the last item of $\B$ packed in period $k$;
binary variables $s_k$, $k=1,\dots,l$, equal to one iff at least one
item of $\B$ is packed in period $k$;
binary variables $y_k$, $k=1,\dots,l$, equal to one iff $a_{[k]}$ is packed;
auxiliary continuous variables $r_k \ge 0$, $k=0,\dots,l$, representing the residual capacity at the end of period $k$, with $r_0 = c$.
Assuming integer data, we obtain the ILP formulation \eqref{eq:objAL}--\eqref{eq:dom2AL}.

\begin{align}
\max \quad
& \sum_{k=1}^{l+1} \sum_{j \in P_k} p(b_j)\, x_{kj}
      \label{eq:objAL} \\
\mbox{s.t.} \quad
& \sum_{k:\, j \in P_k} x_{kj} \le 1
      \qquad j = 1, \dots, n_B \label{eq:onceAL} \\
& r_k = r_{k-1} - \sum_{j \in P_k} w(b_j)\, x_{kj} - w(a_{[k]})\, y_k
      \qquad k = 1, \dots, l \label{eq:capAL} \\
& \sum_{j \in P_{l+1}} w(b_j)\, x_{l+1,j} \le r_l
      \label{eq:lastAL} \\
& r_{k-1} - \sum_{j \in P_k} w(b_j)\, x_{kj} +1 \le w(a_{[k]}) + c\, y_k
      \qquad k = 1, \dots, l \label{eq:discAL} \\
& r_{k-1} - \sum_{j \in P_k} w(b_j)\, x_{kj} + \sum_{j \in P_k} w(b_j)\, v_{kj}
      \ge w(a_{[k]}) - c\,(1 - s_k)
      \qquad k = 1, \dots, l \label{eq:fitAL} \\
& x_{kj} \le s_k
      \qquad k = 1, \dots, l,\ j \in P_k \label{eq:sAL} \\
&\sum_{j \in P_k} v_{kj} = s_k \qquad k = 1, \ldots, l \label{eq:lastitemAL}\\
& v_{kj} \le x_{kj} \qquad k = 1, \ldots, l,\ j \in P_k \label{eq:lastitem-xkj}\\
& x_{kj} \in \{0,1\} \quad k = 1, \dots, l+1,\ j \in P_k \\
&  v_{kj} \in \{0,1\} \quad k = 1, \dots, l,\ j \in P_k \label{eq:dom1AL} \\
& s_k,\, y_k \in \{0,1\} \quad k = 1, \dots, l\\
& r_0 = c,\quad r_k \ge 0 \quad k = 1, \dots, l \label{eq:dom2AL}
\end{align}

The objective function \eqref{eq:objAL} maximizes the profit $\pi(\B)$.
Constraints \eqref{eq:onceAL} ensure that every item in $B$ is packed in at most one period.
The residual capacity at the end of period $k$ 
is defined by \eqref{eq:capAL} as the residual capacity at the end of the previous period minus the weights of the items of $\B$ packed in period $k$ and, if
$a_{[k]}$ is packed, the weight of $a_{[k]}$. 
Together with $r_k \ge 0$, they guarantee that all packed items fit into the knapsack.
Constraint \eqref{eq:lastAL} guarantees that the items of $\B$ packed after the list of $\A$ is exhausted fit into the remaining capacity.
For the case $y_k = 0$, \eqref{eq:discAL} guarantees that 
with the items of $\B$ packed in period $k$, $a_{[k]}$ does not fit into the knapsack.

Constraints \eqref{eq:fitAL} state that, if some item of $\B$ is packed in period $k$, then $a_{[k]}$ still fits into the knapsack right before the last of these items is packed. 
Clearly, $a_{[k]}$ also fits before every other item packed by $\B$ in period $k$ and thus $a_{[k]}$ is still submitted by $\A$ when these items are packed.
For $y_k = 0$, constraints \eqref{eq:discAL} and \eqref{eq:fitAL} together identify the moment in which $a_{[k]}$ is discarded because of the capacity, namely right after the last item of $\B$ packed in period $k$, or at the beginning of period $k$ if no item of $\B$ is packed in it. 
For $y_k = 1$, constraints \eqref{eq:fitAL} are implied by \eqref{eq:capAL} and $r_k \ge 0$.

By \eqref{eq:sAL}, \eqref{eq:lastitemAL} and \eqref{eq:lastitem-xkj}, $s_k = 1$ if and only if at least one item of $\B$ is packed in period $k$, and in this case exactly one last item is selected among these items.
The other items packed within a period can be submitted in any order.

Note that the model does not represent the rule by which an item $a_{[k]}$ is packed, namely that the item submitted by $\B$ in that round does not beat $a_{[k]}$.
Hence, a feasible solution may pack $a_{[k]}$ although the next item of $\B$ to be packed, which belongs to a later period, beats $a_{[k]}$.
Omitting this rule keeps the model compact, with $O(l\, n_B)$ variables, constraints and nonzero coefficients, and does not affect its correctness, as we explain in the following.

From a feasible ILP solution, let $X_k$ be the set of items of $\B$ packed in period $k$, $k = 1, \dots, l+1$, and let $L_\B$ be the list of $\B$ that submits the items of $X_1, X_2, \dots, X_{l+1}$ in this order, where within $X_k$, $k \le l$, the last item is the one with $v_{kj} = 1$.
If $\B$ submits $L_\B$, the game follows the solution period by period, with only one possible exception: the solution packs $a_{[k]}$, while the item $b'$ that follows $X_k$ in $L_\B$ beats $a_{[k]}$.
In this case, in the game, $b'$ is packed in period $k$, before $a_{[k]}$.
However, $a_{[k]}$ still fits afterwards, since both $a_{[k]}$ and $b'$ are packed in the solution, and it is packed later in the same period.
Moving $b'$ to period $k$, as its last item, yields another feasible solution with the same profit values.
Since $b'$ directly follows $X_k$ in $L_\B$, the list $L_\B$ does not change.
Repeating this step, we obtain an equivalent solution that the game follows exactly.
If instead $a_{[k]}$ is not packed, no such case arises: by \eqref{eq:discAL}, $a_{[k]}$ is discarded right after the items of $X_k$, before $b'$ is compared with it.
Hence, with $L_\B$, $\B$ packs exactly the items of $X_1 \cup \dots \cup X_{l+1}$ and obtains the value of the solution.
Conversely, by \cref{th:bestresponse-list}, there exists a best response of $\B$ in which every submitted item is packed, and the outcome of the game with this list gives a feasible solution of the model with the same value.
Therefore, the optimal value of the model is the payoff of a best response, and the list $L_\B$ derived from an optimal solution is a best response of $\B$.

\section{Selective greedy submission list of $\A$}
\label{sec:responseselective}

Given a selective greedy strategy of player $\A$ it will be shown in \cref{th:SelGreedy} that the best response strategy of player $\B$ is also a selective greedy strategy.
This was not the case for arbitrary strategies of $\A$, recall \cref{prop:greedyRatio}.

\begin{theo}
\label{th:SelGreedy}
Against any given selective greedy list of player $\A$, there exists a best response of player $\B$ which is selective greedy.
\end{theo}

\begin{proof}
We first observe that, if both players apply a selective greedy strategy,
the outcome of the game can be described as follows. Let $M$ be the
sequence obtained by merging the submission lists of the two players in
non-increasing order of efficiency, where ties are broken in favor of
player $\A$ and items of the same player keep the order of the list.
Then the packed items are exactly those obtained by scanning $M$ and
packing each item if it fits into the residual capacity. Indeed, in each
round each player submits the first item of its list that still fits,
and the more efficient of the two, i.e.\ the one appearing first in $M$,
is packed. An item that does not fit when it would be submitted is
discarded, and it would not fit in any later round either, since the
residual capacity never increases.

Now consider an optimal strategy of player $\B$, with an arbitrary
submission list, and denote by $A^*$, resp.\ $B^*$, the items eventually
packed by the respective players. Let $G$ be the selective greedy strategy
of $\B$ which submits exactly set $B^*$. We show that, if $\B$ applies $G$,
player $\A$ packs exactly set $A^*$ and player $\B$ packs all items of
$B^*$. This implies that $G$ is a best response of $\B$.

Let $M$ be the merged sequence of the list of $\A$ and of $B^*$ defined
above. We show by induction along $M$ that every item of $\A$ is packed
against $G$ if and only if it belongs to $A^*$, and that every item of
$B^*$ is packed. Consider an item of $M$ and assume that the claim holds
for all items preceding it in $M$. Then the set of items packed so far is
a subset of $A^* \cup B^*$.

If the current item belongs to $A^* \cup B^*$, it fits into the knapsack,
since the items packed so far are a subset of the other items of
$A^* \cup B^*$ and $w(A^*)+w(B^*) \le c$. Hence it is packed.

Otherwise, the current item is some $a \in A \setminus A^*$. Let
$A^*_{<a}$ be the set of items of $A^*$ preceding $a$ in the list of $\A$
and let $B^*_{>a} := \{b \in B^* : e(b) > e(a)\}$. Since the list of $\A$
is sorted by non-increasing efficiency and ties are broken in favor of
$\A$, the items preceding $a$ in $M$ are exactly the items of $\A$
preceding $a$ in its list and the items of $B^*_{>a}$. By the induction
hypothesis, the total weight packed against $G$ when $a$ is considered is
$W_G := w(A^*_{<a}) + w(B^*_{>a})$.
Assume that $a$ fits, i.e.\ $W_G + w(a) \le c$.
In the optimal solution $a$ is not packed, hence it is discarded at some
point of the game because it does not fit. Let $V$ be the total weight
packed at that moment, so that $V + w(a) > c$. In every round before
$a$ is discarded, player $\A$ submits either $a$ or an item preceding $a$
in its list, which has efficiency at least $e(a)$. Therefore every item of
$\B$ packed before $a$ is discarded has efficiency greater than $e(a)$,
i.e.\ it belongs to $B^*_{>a}$, and every item of $\A$ packed in the
meantime belongs to $A^*_{<a}$. This yields $V \le W_G$, and thus
$V + w(a) \le c$, a contradiction. Hence $a$ does not fit and is not
packed against $G$, which completes the induction.
\end{proof}

Note that the structural result of \cref{th:SelGreedy} does not yield the corresponding optimal subset of items to be chosen by $\B$ in the submission list. 
Indeed, this is a relevant question since, e.g., a straightforward greedy response by $\B$ could perform arbitrarily badly as shown by the following \cref{ex:greedyresp}.

\begin{examp}\label{ex:greedyresp}
Consider the following instance with capacity $c \geq 4$.
\begin{center}
\begin{tabular}{|c|c|c||c|c|c|}
\hline
$\A$ & $p(i)$ & $w(i)$ & $\B$ & $p(i)$ & $w(i)$ \\
\hline
$a_1$ & $4$ & $1$ & $b_1$ & $3$ & $1$   \\ \hline
$a_2$ & $2$ & $1$ & $b_2$ & $c$ & $c-2$ \\ \hline
\end{tabular}
\end{center}
Let $\A$ apply the greedy strategy submitting $(a_1, a_2)$.
If player $\B$ follows the greedy strategy $(b_1, b_2)$,
then $a_1$ is packed in the first round, $\B$ packs $b_1$ in the second round and finally also $a_2$ is packed yielding $\pi(\B)=3$.
However, if $\B$ skips $b_1$ and only submits $(b_2)$, then $\A$ still packs its two items but $\B$ can pack $b_2$ in the third round yielding $\pi(\B)=c$.
\end{examp}

In fact, computing the optimal subset to be submitted as a best response of player $\B$ is not an easy problem as stated in the following.

\begin{coro}\label{cor:selective-respons-nonapprox}
If player $\A$ applies a given selective greedy list, then it is weakly NP-hard to compute the best response strategy for $\B$.
Moreover, there is no polynomial time approximation algorithm with a bounded performance ratio for the solution value of player $\B$, unless $P=NP$.
\end{coro}
\begin{proof}
In the proof of Theorem~\ref{th:noapp}, $\A$ has only a single item, and thus every strategy of $\A$ is a selective greedy strategy.
Hence, the reduction from {\sc Partition} in that proof shows both the NP-hardness and the inapproximability result.
Since a best response can be computed in pseudopolynomial time by Theorem~\ref{th:dynpro-selective}, the problem is weakly NP-hard.
\end{proof}

Nevertheless, it is possible to compute a best response for player $\B$ by means of Integer Linear Programming (ILP) or Dynamic Programming (DP).
As a preprocessing step for both approaches we consider the joint sequence of the item lists from both players.

To determine the set of items submitted by $\B$ as a best response via selective greedy, from now on we consider the items of $\B$ ordered by non-increasing efficiencies. 
Also, we denote the $l$ items in the list strategy of $\A$ as $a_{[1]}, a_{[2]} \dots, a_{[l]}$ where the square bracket notation $a_{[j]}$ represents the item in set $A$ in position $j$ in the submission ordering. 
Considering the union of items selected by $\A$ in its list strategy and \emph{all} items of $\B$, we can construct a partitioning into subsets $A_j$ and $B_j$ of consecutive items. 
At first we consider item $a_{[1]}$:
If $e(a_{[1]}) \geq e(b_1)$, we insert item $a_{[1]}$ in the first subset $A_1$ and all subsequent items (according to the ordering of the submissions of $\A$) with efficiency $\geq e(b_1)$, until we reach an item $a_{[h]}$ with $e(a_{[h]}) < e(b_1)$. 
Clearly, there is no way for player $\B$ to avoid the selection of items in $A_1$ that are consecutively submitted and packed if the knapsack capacity permits it. 
If $e(a_{[1]}) < e(b_1)$, set $A_1$ will be empty and $h = 1$. 

After settling $A_1$, we consider $b_1$ and the items of $\B$ with efficiency greater than $e(a_{[h]})$ and put them in set $B_1$. 
Thus, set $B_1$ identifies the winning items against $a_{[h]}$ (the current submission of $\A$) that can be possibly inserted in the knapsack at that point of the game. 
We then insert item $a_{[h]}$ in set $A_2$. 
Analogously to set $A_1$, set $A_2$ identifies the winning items of $\A$ against the remaining items of $\B$.
Consider now item $a_{[h+1]}$. If there are remaining items of $\B$ with efficiency greater than $e(a_{[h+1]})$, these items will constitute set $B_2$ and item $a_{[h+1]}$ will be the first item of set $A_3$. 
Otherwise, $a_{[h+1]}$ will be inserted in $A_2$. 
We recursively apply the previous reasoning until all items of one player are processed. 
After that the remaining items of the other player will be assigned to a final subset.
Eventually, we have identified a combined list of items that we denote as follows:
\begin{equation}\label{eq:subsets}
   A_1, B_1, A_2, B_2, \dots, A_m, B_m
\end{equation}
for some $m \leq \min\{l, n_B\} + 1$. 
This assumption is made without loss of generality since subsets $A_1$ and $B_m$ could as well be empty. 
A pseudocode description of the procedure to generate the combined item list is given in Algorithm~\ref{alg:GenSubsets}.

\begin{algorithm}[H]
	\begin{algorithmic}[1]
	\STATE Let $L = (a_{[1]}, a_{[2]}, \ldots, a_{[l]})$ be the list strategy of player $\A$.
	\STATE Sort the items of player $\B$ by non-increasing efficiency.
	\STATE Set $e(a_{[l+1]}) := -\infty$ and $e(b_{n_B+1}) := -\infty$ (dummy items).
	\STATE $i = 1$, $j = 1$, $k = 1$
	\WHILE{$(i \leq n_B)$ or $(j \leq l)$}
	\STATE $A_k \leftarrow \emptyset$
	\WHILE{$(j \leq l)$ and $(e(a_{[j]}) \geq e(b_i))$}
	\STATE add $a_{[j]}$ to $A_k$
	\STATE $j = j + 1$
	\ENDWHILE
	\STATE $B_k \leftarrow \emptyset$
	\WHILE{$(i \leq n_B)$ and $(e(b_i) > e(a_{[j]}))$}
	\STATE add $b_{i}$ to $B_k$
	\STATE $i = i + 1$
	\ENDWHILE
	\STATE $k = k+1$
	\ENDWHILE
	\STATE Set $m = k-1$, output subsets $A_1, \dots, B_m$.
	\end{algorithmic}
	\caption{Generation procedure of subsets $A_1, \dots, B_m$ for a given selective greedy strategy of player $\A$.}
	\label{alg:GenSubsets}
\end{algorithm}
Note that, since the list of $\A$ is sorted by non-increasing efficiency, the combined list \eqref{eq:subsets} coincides with the merged sequence $M$ defined in the proof of \cref{th:SelGreedy} when $\B$ submits all its items.
Hence, by \cref{th:SelGreedy}, computing a best response of $\B$ amounts to choosing a subset of the items of $\B$ along the sequence \eqref{eq:subsets}, where every item of $\A$ is packed if and only if it fits when it is reached.
Notice that, if subset $A_1$ is not empty, we can consider a residual problem with a reduced capacity, denoted as $c^\prime$, after selecting the items of $A_1$ in the given order of the list.

\medskip
The task of finding the optimal response for $\B$ can be formulated with an Integer Linear Programming (ILP) model.
We introduce binary variables $x_i$ equal to one iff item $b_i \in B$ is packed and binary variables $y_{j}$ equal to one iff item $a_{j} \in A$ is packed. 
We also introduce auxiliary integer variables $\Delta_k$, $k = 1, \dots, m$, which represent the residual knapsack capacity after the insertion of some items in the pairs of subsets $(A_1, B_1), \ldots , (A_k, B_k)$. 
We obtain the following ILP formulation: 

\begin{align}
\max 
&  \sum_{b_i \in B} p(b_i)x_{i}
      \label{eq:obj} \\
\mbox{s.t.} 
&  \sum_{b_i \in {B}_1}  w(b_i)x_{i} + \Delta_1 = c^\prime 
      &  \label{eq:firstint} \\
      &  \sum_{b_i \in {B}_k}  w(b_i)x_{i} + \Delta_k =  \Delta_{k-1} - \sum_{a_j \in {A}_k}  w(a_j)y_j
      \qquad  k= 2, \dots, m \label{eq:otherint} \\
      &  \Delta_{k-1} - w(a_j) - \sum_{\substack{a_h \in {A}_k: \\ a_h \;\prec\; a_j}}  w(a_h)y_h  \geq - c(1- y_j)
      \qquad a_j \in {A}_k,\; k= 2, \dots, m \label{eq:ycon1} \\
       &  \Delta_{k-1} - w(a_j) - \sum_{\substack{a_h \in {A}_k: \\ a_h \;\prec\; a_j}}  w(a_h)y_h  \leq -\eps + c\, y_j
      \qquad a_j \in {A}_k,\; k= 2, \dots, m \label{eq:ycon2} \\
&  x_{i} \in \{0, 1\}  \qquad  b_i \in B \label{eq:Xdomain}  \\
&  y_{j} \in \{0, 1\}  \qquad  a_j \in A \label{eq:Ydomain}  \\
&  \Delta_{k} \in \mathbb{N}_0  \qquad  k = 1, \dots, m \label{eq:Ddomain}  
\end{align}

The objective function  \eqref{eq:obj} maximizes the profit $\pi(\B)$. Constraint \eqref{eq:firstint} ensures a feasible packing of the items in subset $B_1$, namely the sum of the weights of the selected items cannot exceed capacity $c^\prime$. Note that if set $A_1$ is empty, we set $c^\prime = c$. Constraints \eqref{eq:otherint} guarantee feasible insertions of the items of a given subset $B_k$ ($k=2,\dots,m$) by considering the capacity at that point. This capacity is equal to the residual capacity $\Delta_{k-1}$ after the previous pair of subsets minus the weights of the items selected from subset $A_k$. Constraints \eqref{eq:ycon1}-\eqref{eq:ycon2} (where $\eps$ is an arbitrarily small value; for integer data $\eps = 1$ suffices) induce either the selection or the rejection of an item $a_j$ in subset $A_k$ by considering the remaining capacity after the possible selection of items in $A_k$ preceding item $a_j$ in the order. 
Note that the big-$M$ coefficient in \eqref{eq:ycon1}-\eqref{eq:ycon2} must be $c$ rather than $c^\prime$, since the left-hand side can be as small as $-w(a_j)$ and an item $a_j$ may have weight larger than $c^\prime$.
Constraints \eqref{eq:Xdomain}--\eqref{eq:Ddomain} define the domain of the variables. 
An optimal solution of model \eqref{eq:obj}--\eqref{eq:Ddomain} provides an optimal strategy for player $\B$ when player $\A$ employs a given selective greedy strategy.

\medskip

As an alternative to the ILP approach introduced above, we can also use dynamic programming to determine a best response set of items to be submitted in a greedy way by $\B$ against a given selective greedy strategy of $\A$.
We will perform dynamic programming by weights.
During the computation we keep a set of states $S$, where a state $(w,p)\in S$ corresponds to a reachable solution with total weight (considering items of $\A$ and $\B$) of $w\leq c$ and a profit $p$ for $\B$.
In the algorithm we go through the pairs of sets $(A_i, B_i)$ for $i=1,\ldots,m$ as defined in (\ref{eq:subsets}).

For every state $(w,p)$ established after processing $B_{i-1}$, we perform Insert$(A_i, (w,p))$, i.e.\ we consider the items of $A_i$ in the given order of the list and add an item if the capacity allows its insertion.
This results in a new state $(w',p)$ where $w'-w$ equals the weight of the items of $A_i$ that could be added.
Since the Insert procedure may reach the same weight $w'$ from different starting states with different weights, we keep only undominated states and collect them in a set of new states $S^{\prime}$.
At the end of this stage $S^{\prime}$ replaces the previous set of states $S$, since the insertion of items by $\A$ cannot be avoided.

The items of $B_i$ are considered in a similar way as in the state-based dynamic programming algorithm for the standard knapsack problem (see \cite[ch.~3.4]{KePfPi04}).
An item $b_j \in B_i$ is added to every state $(w,p)$ (if the capacity permits) resulting in a new state $(w+w(b_j), p+p(b_j))$.
After all states were considered for an item $b_j$, the new states in set $S^{\prime\prime}$ are merged with the previously generated states $S$ by a simple domination rule:
If there are two states with the same weight, keep the one with the higher profit. In case of a tie, keep the earlier generated state from $S$. 
After execution of the algorithm, the optimal subset to be submitted by $\B$ is given by the state with maximal profit.
A pseudocode description of this algorithm is given in Algorithm~\ref{alg:DP}.

\begin{algorithm}[htbp]
	\begin{algorithmic}[1]
	\STATE Let $S$ be a set of states $(w,p)$ initialized by $S=\{(0,0)\}$.
	\FOR{$i=1,\ldots,m$}
       \STATE $S^{\prime} \leftarrow \emptyset$
		\FORALL{$(w,p)\in S$}
		 \STATE Insert$(A_i, (w,p))$ yields a new state $(w',p)$ 
		 \IF{there exists a state $(w',p') \in S^{\prime}$}
		 \STATE replace $(w',p')$ by $(w',\max\{p',p\})$
        \ELSE 
        \STATE add $(w',p)$ to $S^{\prime}$		 
		 \ENDIF
		\ENDFOR
		\STATE $S \leftarrow S^{\prime}$
		\FORALL{$b_j \in B_i$}
		    \STATE $S^{\prime\prime} \leftarrow \emptyset$
		    \FORALL{$(w,p)\in S$}
		      \IF{$w+w(b_j)\leq c$}
		      \STATE add a new state $(w+w(b_j), p+p(b_j))$ to $S^{\prime\prime}$
		      \ENDIF
		    \ENDFOR
		 \STATE $S
		 \leftarrow$ Merge$(S,S^{\prime\prime})$
		\ENDFOR
	\ENDFOR
    \end{algorithmic}
     \caption{Dynamic Program for the best response of $\B$ against a given selective greedy strategy of $\A$.}
    \label{alg:DP}
\end{algorithm}   

\medskip
Concerning the running time, let $n=n_A+n_B$. The number of states in $S$ can be at most $c+1$, since there will be at most one state for every weight value.
Every item of $\A$ is considered exactly once in the Insert procedure for every state. 
Thus, the $n_A$ items of $\A$ contribute $O(nc)$ to the running time.
After sorting all items of $\B$, every item of $\B$ is added (if possible) to every state in constant time, requiring again $O(nc)$ time.
Merging two sets of states can be done in one pass in $O(c)$ time and will be performed once for every item of $\B$, i.e.\ $n_B$ times.
Therefore, we have a total running time of $O(nc)$ after sorting the items.

\begin{theo}\label{th:dynpro-selective}
A best response set for player $\B$ against a selective greedy strategy of player $\A$ can be computed in
$O(nc+ n\log n)$ time.
\end{theo}

\medskip
For the standard knapsack problem, as well as for many of its relatives, one can derive fully polynomial approximation schemes (FPTAS) by constructing a dynamic program by profits and scaling the profit space.
However, the inapproximability result shown in Corollary~\ref{cor:selective-respons-nonapprox} rules out the existence of an FPTAS for the value of the best response strategy of $\B$.

Indeed, exchanging the roles of weights and profits in the above dynamic program would not work, since no simple dominance relation between states holds. 
The optimal solution of $\B$ may require some state $(w,p)$ although a dominating state $(w',p)$ with $w'<w$ exists, but the larger weight $w$ is necessary to block some item of $\A$.
Therefore, one would have to store all reachable weights for every profit value, which requires a number of states depending on both profits and weights.
Such a pseudopolynomial algorithm could not be made polynomial by scaling the profit space.

\section{Computational results}\label{sec:compres}

In this section, we evaluate the methods for computing a best response of $\B$ on instances of different size and type.
The goal is twofold: assessing the practical behavior of the dynamic program in Algorithm \ref{alg:DP} and of the ILP formulations, and measuring how much $\B$ gains with a best response with respect to the simple strategy of submitting all its items by non-increasing efficiency.
We consider the uncorrelated and strongly correlated instances of the library \emph{kplib} for the knapsack problem (\texttt{https://github.com/likr/kplib}) with data range $R = 1000$, i.e., with weights in $[1, R]$, and $n = 50$, 100, 200, 500, 1000, 2000, 5000 and 10000 items, with 10 instances for every class and value of $n$.
In each instance, player $\A$ gets the first $n/2$ items of the instance file and player $\B$ the other $n/2$ items. The capacity is $c = \sum_{i=1}^n w(i)/2$ or $c = \sum_{i=1}^n w(i)/4$ (values are rounded down to the nearest integer).
We consider three submission lists of $\A$.
In the \emph{greedy} list, $\A$ submits all its items by non-increasing efficiency.
In the \emph{knapsack} list, $\A$ computes an optimal solution of the knapsack problem on its own items with capacity $c/2$ and submits these items by non-increasing efficiency.
In the \emph{random} list, $\A$ submits all its items in the order of the instance file, which is random.
The greedy and knapsack lists are selective greedy, so that the dynamic program, denoted by DP, and the ILP model \eqref{eq:obj}--\eqref{eq:Ddomain} for selective greedy lists, denoted by ILP-SG, can be applied.
For all lists, we can use the general ILP model \eqref{eq:objAL}--\eqref{eq:dom2AL}, denoted by ILP-GEN.
All methods are implemented in C++, and the ILP models are solved by Gurobi 14.0 with one thread, a time limit of 300 seconds, and the relative MIP gap tolerance set to 0.\footnote{The experiments were run on a PC with an Intel Core i7-1360P CPU at 2.2 GHz and 16 GB of RAM, running Windows 11.}
In Tables~\ref{tab:res1a}--\ref{tab:res3}, each row refers to the 10 instances with the same class, number of items $n$ and, where indicated, capacity $c$, and the values are averages over these instances.
The classes are denoted by unc.\ (uncorrelated) and s.c.\ (strongly correlated).
For the DP, column \emph{time} reports the running time in seconds, including the reconstruction of an optimal solution.
For the ILP models, column \emph{opt} reports the number of instances solved to optimality within the time limit, out of the 10 instances, and column \emph{time} the solver time of Gurobi in seconds, without the construction of the model, where the instances not solved to optimality count with the time limit.
A dash for ILP-GEN in Tables~\ref{tab:res1a} and~\ref{tab:res1b} means that the model was not run.

As a general observation, the running times of the DP and ILP-SG show only minor differences between the uncorrelated and strongly correlated instances, unlike many other knapsack-type problems~\cite{KePfPi04}, while the behavior of ILP-GEN varies more between the two classes, without a clear trend.
For this reason, we did not include other classes of instances in the computational tests.

\paragraph{Selective greedy lists}
Tables~\ref{tab:res1a} and~\ref{tab:res1b} show that both the DP and ILP-SG solve all the 640 runs to optimality, up to $n = 10000$.
The running time of the DP grows with $nc$, in line with its complexity.
On average the running time is at most 0.11 seconds for $n \le 1000$ and between 6.45 and 23.86 seconds in the largest instances with $n = 10000$.
On these instances, ILP-SG is even faster: its average solver time is at most 1.32 seconds, and 85\% of all its runs are solved at the root node.
Indeed, ILP-SG is a compact knapsack-type model, with $O(n)$ variables.
On the other hand, the DP has a guaranteed pseudopolynomial running time that does not depend on the structure of the instance, whereas the behavior of the solver is less predictable.
For example, one strongly correlated instance with $n = 500$ required 15 seconds for ILP-SG, and 0.02 seconds for the DP.
It can be observed that on larger instances running times are generally higher for greedy lists of $\A$ (Table~\ref{tab:res1a}) than for knapsack lists (Table~\ref{tab:res1b}), in particular for the ILP approaches, which could be explained by the fact that knapsack lists are shorter.

\begin{table}[htbp]
\centering
\renewcommand{\thetable}{1.a}
\caption{DP, ILP-SG and ILP-GEN, greedy list of $\A$: all items sorted by efficiency.}\label{tab:res1a}
{\small\setlength{\tabcolsep}{2pt}
\begin{tabular}{lrrrrrrrrrrr}
\toprule
 &  & \multicolumn{5}{c}{$c = \sum_{i=1}^n w(i)/2$} & \multicolumn{5}{c}{$c = \sum_{i=1}^n w(i)/4$} \\
\cmidrule(lr){3-7}\cmidrule(lr){8-12}
 &  & \multicolumn{1}{c}{DP} & \multicolumn{2}{c}{ILP-SG} & \multicolumn{2}{c}{ILP-GEN} & \multicolumn{1}{c}{DP} & \multicolumn{2}{c}{ILP-SG} & \multicolumn{2}{c}{ILP-GEN} \\
\cmidrule(lr){3-3}\cmidrule(lr){4-5}\cmidrule(lr){6-7}\cmidrule(lr){8-8}\cmidrule(lr){9-10}\cmidrule(lr){11-12}
class & $n$ & time & opt & time & opt & time & time & opt & time & opt & time \\
\midrule
unc. & 50 & $<$0.01 & 10/10 & $<$0.01 & 10/10 & 0.10 & $<$0.01 & 10/10 & $<$0.01 & 10/10 & 0.06 \\
 & 100 & $<$0.01 & 10/10 & $<$0.01 & 10/10 & 0.41 & $<$0.01 & 10/10 & $<$0.01 & 10/10 & 0.28 \\
 & 200 & $<$0.01 & 10/10 & 0.01 & 10/10 & 6.10 & $<$0.01 & 10/10 & 0.01 & 10/10 & 1.76 \\
 & 500 & 0.03 & 10/10 & 0.03 & 10/10 & 77.89 & 0.01 & 10/10 & 0.02 & 10/10 & 38.88 \\
 & 1000 & 0.10 & 10/10 & 0.04 & 1/10 & 289.48 & 0.06 & 10/10 & 0.05 & 6/10 & 228.55 \\
 & 2000 & 0.41 & 10/10 & 0.08 & - & - & 0.24 & 10/10 & 0.10 & - & - \\
 & 5000 & 2.77 & 10/10 & 0.24 & - & - & 1.48 & 10/10 & 0.25 & - & - \\
 & 10000 & 14.05 & 10/10 & 0.61 & - & - & 13.02 & 10/10 & 1.32 & - & - \\
\midrule
s.c. & 50 & $<$0.01 & 10/10 & $<$0.01 & 10/10 & 0.23 & $<$0.01 & 10/10 & $<$0.01 & 10/10 & 0.05 \\
 & 100 & $<$0.01 & 10/10 & 0.01 & 10/10 & 9.76 & $<$0.01 & 10/10 & $<$0.01 & 10/10 & 0.71 \\
 & 200 & $<$0.01 & 10/10 & $<$0.01 & 9/10 & 32.45 & $<$0.01 & 10/10 & 0.01 & 10/10 & 5.14 \\
 & 500 & 0.02 & 10/10 & 0.02 & 10/10 & 62.02 & 0.01 & 10/10 & 0.02 & 10/10 & 37.08 \\
 & 1000 & 0.08 & 10/10 & 0.04 & 3/10 & 263.24 & 0.05 & 10/10 & 0.05 & 5/10 & 270.69 \\
 & 2000 & 0.41 & 10/10 & 0.09 & - & - & 0.24 & 10/10 & 0.10 & - & - \\
 & 5000 & 2.66 & 10/10 & 0.17 & - & - & 1.45 & 10/10 & 0.22 & - & - \\
 & 10000 & 23.86 & 10/10 & 0.66 & - & - & 11.60 & 10/10 & 1.06 & - & - \\
\bottomrule
\end{tabular}}
\end{table}

\begin{table}[htbp]
\centering
\renewcommand{\thetable}{1.b}
\caption{DP, ILP-SG and ILP-GEN, knapsack list of $\A$: knapsack solution sorted by efficiency.}\label{tab:res1b}
{\small\setlength{\tabcolsep}{2pt}
\begin{tabular}{lrrrrrrrrrrr}
\toprule
 &  & \multicolumn{5}{c}{$c = \sum_{i=1}^n w(i)/2$} & \multicolumn{5}{c}{$c = \sum_{i=1}^n w(i)/4$} \\
\cmidrule(lr){3-7}\cmidrule(lr){8-12}
 &  & \multicolumn{1}{c}{DP} & \multicolumn{2}{c}{ILP-SG} & \multicolumn{2}{c}{ILP-GEN} & \multicolumn{1}{c}{DP} & \multicolumn{2}{c}{ILP-SG} & \multicolumn{2}{c}{ILP-GEN} \\
\cmidrule(lr){3-3}\cmidrule(lr){4-5}\cmidrule(lr){6-7}\cmidrule(lr){8-8}\cmidrule(lr){9-10}\cmidrule(lr){11-12}
class & $n$ & time & opt & time & opt & time & time & opt & time & opt & time \\
\midrule
unc. & 50 & $<$0.01 & 10/10 & $<$0.01 & 10/10 & 0.04 & $<$0.01 & 10/10 & $<$0.01 & 10/10 & 0.04 \\
 & 100 & $<$0.01 & 10/10 & $<$0.01 & 10/10 & 0.22 & $<$0.01 & 10/10 & $<$0.01 & 10/10 & 0.11 \\
 & 200 & $<$0.01 & 10/10 & $<$0.01 & 10/10 & 1.57 & $<$0.01 & 10/10 & 0.01 & 10/10 & 0.36 \\
 & 500 & 0.02 & 10/10 & $<$0.01 & 10/10 & 32.54 & $<$0.01 & 10/10 & $<$0.01 & 10/10 & 5.49 \\
 & 1000 & 0.11 & 10/10 & 0.02 & 5/10 & 182.10 & 0.03 & 10/10 & 0.01 & 8/10 & 88.51 \\
 & 2000 & 0.27 & 10/10 & 0.04 & - & - & 0.14 & 10/10 & 0.04 & - & - \\
 & 5000 & 1.68 & 10/10 & 0.07 & - & - & 0.87 & 10/10 & 0.05 & - & - \\
 & 10000 & 20.05 & 10/10 & 0.27 & - & - & 7.58 & 10/10 & 0.24 & - & - \\
\midrule
s.c. & 50 & $<$0.01 & 10/10 & $<$0.01 & 10/10 & 0.19 & $<$0.01 & 10/10 & 0.01 & 10/10 & 27.03 \\
 & 100 & $<$0.01 & 10/10 & 0.02 & 10/10 & 0.23 & $<$0.01 & 10/10 & 0.03 & 10/10 & 0.12 \\
 & 200 & $<$0.01 & 10/10 & $<$0.01 & 10/10 & 0.44 & $<$0.01 & 10/10 & 0.02 & 9/10 & 30.51 \\
 & 500 & 0.02 & 10/10 & 1.52 & 9/10 & 34.15 & $<$0.01 & 10/10 & 0.06 & 10/10 & 7.81 \\
 & 1000 & 0.06 & 10/10 & 0.02 & 7/10 & 125.01 & 0.03 & 10/10 & 0.02 & 8/10 & 119.49 \\
 & 2000 & 0.28 & 10/10 & 0.04 & - & - & 0.13 & 10/10 & 0.02 & - & - \\
 & 5000 & 1.77 & 10/10 & 0.09 & - & - & 0.82 & 10/10 & 0.03 & - & - \\
 & 10000 & 19.29 & 10/10 & 0.11 & - & - & 6.45 & 10/10 & 0.08 & - & - \\
\bottomrule
\end{tabular}}
\end{table}

The general ILP, which does not exploit the structure of selective greedy lists, is much slower on the same lists.
It solves all but 3 of the 320 runs with $n \le 500$, with average times up to about 78 seconds, but only 43 of the 80 runs with $n = 1000$.
For this reason, we did not run it for $n \ge 2000$.
Note that ILP-GEN has $O(l\, n_B)$ variables, e.g., about $2.5 \cdot 10^5$ for $n = 1000$ and the greedy list, while ILP-SG has about 1250 variables.
These results show the benefit of exploiting the structure of best responses against selective greedy lists.

\paragraph{Arbitrary lists}
Table~\ref{tab:res2} reports the results of ILP-GEN for the random list of $\A$, where column \emph{gap} gives the average gap, in \%, between the upper bound and the value of the best solution found, over the instances not solved to optimality.
All runs with $n \le 500$ but one are solved to optimality, with average times of at most 54 seconds, as well as 32 of the 40 runs with $n = 1000$.
For $n = 2000$, where the model has about $10^6$ variables, only 10 of the 40 runs are solved.
For the other runs, the average gap is about 34\% for strongly correlated instances and between 80\% and 100\% for uncorrelated instances, since the solver finds only poor feasible solutions. 
Interestingly, ILP-GEN performs better on the random list than on the greedy list: for $n = 1000$, it solves 32 of the 40 runs, against 15 of the 40 runs for the greedy list (Table~\ref{tab:res1a}).
Since both lists contain all the items of $\A$ (unlike the knapsack list), and each set $P_k$ only depends on the item $a_{[k]}$ and not on its position in the list, the two models have exactly the same number of variables and constraints.
Hence, the difference is due to the order of the list and not to the size of the model.
Overall, against arbitrary lists, ILP-GEN solves all instances with up to 500 items but one, and most instances with 1000 items.

\begin{table}[htbp]
\centering
\renewcommand{\thetable}{2}
\caption{ILP-GEN, random list of $\A$: all items in random order.}\label{tab:res2}
{\small\setlength{\tabcolsep}{4pt}
\begin{tabular}{lrrrrrrr}
\toprule
 &  & \multicolumn{3}{c}{$c = \sum_{i=1}^n w(i)/2$} & \multicolumn{3}{c}{$c = \sum_{i=1}^n w(i)/4$} \\
\cmidrule(lr){3-5}\cmidrule(lr){6-8}
 &  & \multicolumn{3}{c}{ILP-GEN} & \multicolumn{3}{c}{ILP-GEN} \\
\cmidrule(lr){3-5}\cmidrule(lr){6-8}
class & $n$ & opt & time & gap & opt & time & gap \\
\midrule
unc. & 50 & 10/10 & 0.04 & 0.00 & 10/10 & 0.07 & 0.00 \\
 & 100 & 10/10 & 0.16 & 0.00 & 10/10 & 0.21 & 0.00 \\
 & 200 & 10/10 & 1.78 & 0.00 & 10/10 & 0.74 & 0.00 \\
 & 500 & 10/10 & 7.95 & 0.00 & 10/10 & 3.99 & 0.00 \\
 & 1000 & 7/10 & 139.65 & 0.11 & 10/10 & 32.77 & 0.00 \\
 & 2000 & 0/10 & 300.00 & 79.94 & 2/10 & 284.12 & 99.99 \\
\midrule
s.c. & 50 & 10/10 & 0.17 & 0.00 & 10/10 & 0.15 & 0.00 \\
 & 100 & 10/10 & 0.21 & 0.00 & 10/10 & 0.23 & 0.00 \\
 & 200 & 10/10 & 2.49 & 0.00 & 10/10 & 0.79 & 0.00 \\
 & 500 & 10/10 & 25.28 & 0.00 & 9/10 & 54.38 & 0.04 \\
 & 1000 & 6/10 & 191.21 & 2.75 & 9/10 & 107.55 & 0.02 \\
 & 2000 & 4/10 & 238.32 & 33.86 & 4/10 & 277.82 & 33.90 \\
\bottomrule
\end{tabular}}

\end{table}

\paragraph{Value of the best response}
Table~\ref{tab:res3} compares the payoff $\pi_{best}$ of a best response of $\B$ with the payoff $\pi_{greedy}$ that $\B$ obtains by submitting all its items by non-increasing efficiency, for the three lists of $\A$.
Column \emph{gain} gives the average 
percentage gain relative to $\pi_{best}$, i.e.\ $100\cdot(\pi_{best}-\pi_{greedy})/\pi_{best}$, which is 0 when the two values coincide.
Column \emph{\% inst.} reports the percentage of instances with $\pi_{best} > \pi_{greedy}$ (in all other cases $\pi_{best} = \pi_{greedy}$).
Only the instances for which a best response is known, i.e., solved to optimality by some method, are counted.
The best response is strictly better in 64\% of the runs, and in at least half of the instances in 67 of the 87 groups.
However, the average gain is small: it is at most 5.41\%, for strongly correlated instances with $n = 50$, $c = \sum_{i=1}^n w(i)/4$ and the random list.
Moreover, it tends to decrease with $n$, as the items become small with respect to the capacity, down to at most 0.27\% for $n \ge 1000$.
The largest gains are obtained for strongly correlated instances, in particular with smaller capacity, and when the list of $\A$ is not greedy.
Note that, for the random list with $n \ge 500$, the values refer only to the instances solved by ILP-GEN, e.g., to 2 or 4 instances for $n = 2000$, and a dash means that ILP-GEN was not run ($n \ge 5000$) or did not solve any instance.

Hence, the greedy strategy of $\B$ is not optimal in most instances, yet in general it provides good solutions close to a best response in value.

\begin{table}[htbp]
\centering
\renewcommand{\thetable}{3}
\caption{Best response vs greedy response of $\B$.}\label{tab:res3}
{\small\setlength{\tabcolsep}{4pt}
\begin{tabular}{llrrrrrrr}
\toprule
 &  &  & \multicolumn{2}{c}{$\A$: greedy} & \multicolumn{2}{c}{$\A$: knapsack} & \multicolumn{2}{c}{$\A$: random} \\
\cmidrule(lr){4-5}\cmidrule(lr){6-7}\cmidrule(lr){8-9}
$c$ & class & $n$ & gain & \% inst. & gain & \% inst. & gain & \% inst. \\
\midrule
$\sum_{i=1}^n w(i)/2$ & unc. & 50 & 0.19 & 20 & 0.25 & 40 & 0.49 & 40 \\
 &  & 100 & 0.42 & 60 & 0.34 & 60 & 0.26 & 60 \\
 &  & 200 & 0.35 & 80 & 0.11 & 70 & 0.01 & 20 \\
 &  & 500 & 0.12 & 80 & 0.07 & 80 & 0.01 & 30 \\
 &  & 1000 & 0.05 & 80 & 0.02 & 90 & 0.00 & 29 \\
 &  & 2000 & 0.01 & 80 & 0.01 & 100 & - & - \\
 &  & 5000 & 0.01 & 80 & 0.01 & 90 & - & - \\
 &  & 10000 & 0.00 & 80 & 0.00 & 90 & - & - \\
\midrule
 & s.c. & 50 & 1.99 & 60 & 2.02 & 50 & 2.05 & 60 \\
 &  & 100 & 1.28 & 50 & 1.47 & 60 & 0.74 & 40 \\
 &  & 200 & 0.33 & 40 & 0.66 & 50 & 0.88 & 70 \\
 &  & 500 & 0.06 & 40 & 0.27 & 60 & 0.32 & 80 \\
 &  & 1000 & 0.13 & 40 & 0.13 & 50 & 0.14 & 50 \\
 &  & 2000 & 0.08 & 60 & 0.06 & 50 & 0.03 & 50 \\
 &  & 5000 & 0.02 & 40 & 0.03 & 90 & - & - \\
 &  & 10000 & 0.01 & 40 & 0.02 & 60 & - & - \\
\midrule
$\sum_{i=1}^n w(i)/4$ & unc. & 50 & 0.15 & 40 & 0.84 & 60 & 2.11 & 70 \\
 &  & 100 & 0.76 & 50 & 0.53 & 50 & 0.65 & 40 \\
 &  & 200 & 0.13 & 40 & 0.14 & 60 & 0.24 & 60 \\
 &  & 500 & 0.16 & 70 & 0.13 & 90 & 0.20 & 100 \\
 &  & 1000 & 0.04 & 40 & 0.07 & 80 & 0.10 & 100 \\
 &  & 2000 & 0.09 & 100 & 0.05 & 100 & 0.03 & 100 \\
 &  & 5000 & 0.02 & 60 & 0.00 & 60 & - & - \\
 &  & 10000 & 0.02 & 80 & 0.01 & 90 & - & - \\
\midrule
 & s.c. & 50 & 1.28 & 40 & 4.47 & 70 & 5.41 & 80 \\
 &  & 100 & 0.85 & 50 & 2.04 & 80 & 2.98 & 90 \\
 &  & 200 & 1.11 & 80 & 1.52 & 80 & 1.68 & 100 \\
 &  & 500 & 0.03 & 20 & 0.39 & 80 & 0.63 & 100 \\
 &  & 1000 & 0.19 & 70 & 0.19 & 90 & 0.27 & 100 \\
 &  & 2000 & 0.06 & 30 & 0.06 & 60 & 0.17 & 100 \\
 &  & 5000 & 0.02 & 50 & 0.03 & 60 & - & - \\
 &  & 10000 & 0.01 & 30 & 0.01 & 60 & - & - \\
\bottomrule
\end{tabular}}
\end{table}

\section{Conclusions}\label{sec:conc}
We introduced the Competitive Knapsack Game, in which two players compete for a knapsack of limited capacity and a neutral mechanism packs, in every round, the more efficient of the two submitted items.
Analyzing the game from the perspective of player $\B$, 
we showed that without knowledge of the strategy of $\A$, player $\B$ may obtain a payoff arbitrarily smaller than the best obtainable one, whereas against a known list strategy there is always a best response in which all submitted items are packed.
The game turned out to be hard from several points of view: the bilevel problem of $\A$ is $\Sigma_2^p$-complete, pure Nash equilibria may not exist in list strategies, and both the price of anarchy and the price of stability are unbounded.
Computing a best response of $\B$ is strongly NP-hard and inapproximable against an arbitrary list of $\A$, while against selective greedy lists it is only weakly NP-hard, though still inapproximable, and can be solved by a pseudopolynomial dynamic program.
Our computational results confirm this difference: best responses against selective greedy lists are computed within seconds for instances with 10000 items, whereas the general ILP model solves most instances only up to 1000 items.

Several questions remain open. A natural variant is the game without reuse of items, in which the losing item is discarded, as in one of the settings of~\cite{NiPa11}; it would be interesting to understand which of our results carry over to this case.
Further directions include games with more than two players, other selection rules of the decision mechanism, and stronger formulations or exact algorithms for best responses against arbitrary lists.
A different perspective would be opened up by omitting or relaxing the assumption of public information.
If players have only limited knowledge of the items of the other player, or possibly even of their own items, as in an online setting, other strategy concepts would have to be considered and analyzed.

\section*{Declaration of generative AI and AI-assisted technologies in the manuscript preparation process}

During the preparation of this work, the authors used ChatGPT-6 (OpenAI) and Claude Opus (Anthropic) for language editing, proofreading, and support in coding the implementations for the computational experiments.
After using these tools, the authors reviewed and edited the content as needed and assume full responsibility for the content of the article.

\bibliographystyle{abbrv}  
\bibliography{ref_game}

\appendix
\setcounter{table}{0}

\section{Payoff tables for the instance of \cref{prop:noPNE}}
\label{app:noPNE}

Table~\ref{tab:noPNE} reports the payoffs $(\pi(\A),\pi(\B))$ for all pairs of
list strategies in the instance used in the proof of \cref{prop:noPNE}.
Rows correspond to the lists of $\B$ and columns to the lists of $\A$.
A payoff of $\A$ is underlined if the list of $\A$ is a best response to the
list of $\B$ in that row, i.e.\ if it is maximal within the row; a payoff of
$\B$ is underlined if the list of $\B$ is a best response to the list of $\A$
in that column, i.e.\ if it is maximal within the column. A PNE would
correspond to an entry with both values underlined. The superscript $g$
marks selective greedy strategies. Table~\ref{tab:noPNEgreedy} reports the same
payoffs restricted to selective greedy strategies, with best responses
computed within this restricted strategy space.

\begin{table}[htbp]
\centering
\small
\caption{Payoffs $(\pi(\A),\pi(\B))$ for all pairs of list strategies in the
instance of \cref{prop:noPNE}. Underlined values are best responses; the
superscript $g$ marks selective greedy strategies. No entry has both values
underlined.}
\label{tab:noPNE}
\begin{tabular}{l|ccccc}
$\B$ \textbackslash{} $\A$ & $\emptyset^g$ & $(a_1)^g$ & $(a_2)^g$ & $(a_1,a_2)$ & $(a_2,a_1)^g$ \\ \hline
$\emptyset^g$     & $0,0$  & $\underline{20},0$ & $16,0$ & $\underline{20},0$ & $16,0$ \\
$(b_1)^g$         & $0,6$  & $\underline{20},6$ & $16,6$ & $\underline{20},6$ & $16,6$ \\
$(b_2)^g$         & $0,11$ & $\underline{20},0$ & $16,\underline{11}$ & $\underline{20},0$ & $16,\underline{11}$ \\
$(b_3)^g$         & $0,10$ & $0,10$ & $\underline{16},10$ & $\underline{16},10$ & $\underline{16},10$ \\
$(b_1,b_2)^g$     & $0,17$ & $\underline{20},6$ & $16,6$ & $\underline{20},6$ & $16,6$ \\
$(b_1,b_3)$       & $0,16$ & $0,16$ & $\underline{16},6$ & $0,16$ & $\underline{16},6$ \\
$(b_2,b_1)$       & $0,17$ & $\underline{20},6$ & $16,\underline{11}$ & $\underline{20},6$ & $16,\underline{11}$ \\
$(b_2,b_3)$       & $0,21$ & $\underline{20},0$ & $16,\underline{11}$ & $\underline{20},0$ & $16,\underline{11}$ \\
$(b_3,b_1)^g$     & $0,16$ & $0,16$ & $\underline{16},10$ & $\underline{16},10$ & $\underline{16},10$ \\
$(b_3,b_2)^g$     & $0,21$ & $0,21$ & $\underline{16},10$ & $\underline{16},10$ & $\underline{16},10$ \\
$(b_1,b_2,b_3)$   & $0,\underline{27}$ & $\underline{20},6$ & $16,6$ & $\underline{20},6$ & $16,6$ \\
$(b_1,b_3,b_2)$   & $0,\underline{27}$ & $0,\underline{27}$ & $\underline{16},6$ & $0,\underline{27}$ & $\underline{16},6$ \\
$(b_2,b_1,b_3)$   & $0,\underline{27}$ & $\underline{20},6$ & $16,\underline{11}$ & $\underline{20},6$ & $16,\underline{11}$ \\
$(b_2,b_3,b_1)$   & $0,\underline{27}$ & $\underline{20},6$ & $16,\underline{11}$ & $\underline{20},6$ & $16,\underline{11}$ \\
$(b_3,b_1,b_2)^g$ & $0,\underline{27}$ & $0,\underline{27}$ & $\underline{16},10$ & $\underline{16},10$ & $\underline{16},10$ \\
$(b_3,b_2,b_1)$   & $0,\underline{27}$ & $0,\underline{27}$ & $\underline{16},10$ & $\underline{16},10$ & $\underline{16},10$ \\
\end{tabular}
\end{table}

\begin{table}[htbp]
\centering
\small
\caption{Payoffs $(\pi(\A),\pi(\B))$ for all pairs of selective greedy
strategies in the instance of \cref{prop:noPNE}. Underlined values are best
responses within the selective greedy strategy space. No entry has both
values underlined.}
\label{tab:noPNEgreedy}
\begin{tabular}{l|cccc}
$\B$ \textbackslash{} $\A$ & $\emptyset$ & $(a_1)$ & $(a_2)$ & $(a_2,a_1)$ \\ \hline
$\emptyset$     & $0,0$  & $\underline{20},0$ & $16,0$ & $16,0$ \\
$(b_1)$         & $0,6$  & $\underline{20},6$ & $16,6$ & $16,6$ \\
$(b_2)$         & $0,11$ & $\underline{20},0$ & $16,\underline{11}$ & $16,\underline{11}$ \\
$(b_3)$         & $0,10$ & $0,10$ & $\underline{16},10$ & $\underline{16},10$ \\
$(b_1,b_2)$     & $0,17$ & $\underline{20},6$ & $16,6$ & $16,6$ \\
$(b_3,b_1)$     & $0,16$ & $0,16$ & $\underline{16},10$ & $\underline{16},10$ \\
$(b_3,b_2)$     & $0,21$ & $0,21$ & $\underline{16},10$ & $\underline{16},10$ \\
$(b_3,b_1,b_2)$ & $0,\underline{27}$ & $0,\underline{27}$ & $\underline{16},10$ & $\underline{16},10$ \\
\end{tabular}
\end{table}

\end{document}